\documentclass[final]{IEEEtran}

\usepackage{tikz}

\usepackage{bm}
\usepackage{microtype}

\newcommand{\muone}{\mu_1}
\newcommand{\muinf}{\mu_\infty}
\newcommand{\mutwo}{\mu_2}
\newcommand{\mustar}{\mu_*}
 
\usetikzlibrary{arrows.meta}
\usetikzlibrary{shapes.geometric, positioning}

\usepackage{graphicx}
\usepackage{amsmath}
\usepackage{amsthm}
\usepackage{amssymb}
\usepackage{tikz}
\usepackage{pgfplots}
\usetikzlibrary{positioning,calc}
\usepackage{amsmath}
\usepackage{comment}
\usepackage{url}
\usepackage{hyperref}

\usepackage{mleftright}
\usepackage{todonotes}

\newcommand{\diag}{\operatorname{diag}}

 \newcommand{\ii}{\mathrm{i}}

\newcommand{\be}{\begin{equation}}
\newcommand{\ee}{\end{equation}}
\newcommand{\R}{\mathbb R}

\newcommand{\abs}{\operatorname{abs}}

\newtheorem{Theorem}{Theorem}

\newtheorem{Proposition}{Proposition}
\newtheorem{Lemma}{Lemma}
\newtheorem{Corollary}{Corollary} 

\newtheorem{Remark} {Remark}
\newtheorem{Example} {Example}

\newcommand{\mestar}{\mu_*}

\title{  Contraction with respect to the maximum subset-sum norm: theory and applications  \thanks{The work of RO was supported in part by the Air Force Office of Scientific Research, under award numbers FA9550-23-1-0175 and FA9550-25-1-0223, and in part by the Viterbi Fellowship, Technion-IIT.  }     }

\author{Ron Ofir  
  and Michael Margaliot
\thanks{RO  is    with the Department of Electrical Engineering,
Yale University, CT, USA.\\
MM is with the School of  ECE,
		and the Sagol School of Neuroscience, 
		Tel-Aviv University, Tel-Aviv~69978, Israel.
        Correspondence:  \texttt{ron.ofir@yale.edu}
        }%
}

\begin{document}

\maketitle

\begin{abstract}
We study contraction with respect to the maximum subset-sum norm, an orthant-monotonic norm that is not absolute. 
We derive an explicit formula for the induced matrix norm and matrix
measure in terms of the entries of the matrix. For an~\(n\times n\) matrix, this yields a necessary and sufficient condition for contraction involving~\(n^2\) inequalities.
 We also characterize the linear isometries of the new  norm and derive conditions for contraction and non-expansiveness of rank-one perturbations.
  Several linear and nonlinear examples demonstrate the advantages of the maximum subset-sum norm over absolute norms. These include a cyclic matrix family for which the three standard matrix measures fail to establish contraction, as well as nonlinear systems with mixed-sign interactions, including the Goodwin gene-regulation model.   Taken together, these results broaden the scope of contraction theory beyond absolute norms and provide new tools for establishing contraction in nonlinear systems with mixed-sign interactions.
\end{abstract}



\section{Introduction}

 Let~$|\cdot|:\R^n\to\R_{\geq0 }$ be a norm on $\R^n$. 
 The induced matrix norm is
 \[
 \|A\|:=\max_{|x|=1}|Ax|,
 \] and the induced matrix measure (also called logarithmic norm~\cite{strom1975logarithmic,book_log_norm}) is
 \[
\mu(A):=\lim_{\varepsilon\to 0^+}\frac{\|I_n+\varepsilon A  \| -1}{\varepsilon} .
\]

Induced matrix norms and matrix measures play an important role in many fields of applied mathematics.
Examples include 
 numerical linear algebra~\cite{strom1975logarithmic},  
  the asymptotic analysis of nonlinear dynamical systems using contraction theory~\cite{sontag_cotraction_tutorial,LOHMILLER1998683,bullo_contraction,kordercont}, and control synthesis~\cite{Manchester2015ControlCM,billo_seperation_contraction}. 

One reason for the usefulness of matrix measures is that for some norms the induced matrix measure has a closed-form expression.  This yeilds easy to verify sufficient conditions for contraction. For a scalar $z\in\R$, let~$\abs(z)$ denote the absolute value of~$z$. 
 For~$p\geq 1$, 
the~$\ell_p$ norm of a vector $x\in\R^n$ 
is~$|x|_p : =\left (\sum_{i=1}^n (\abs(x_i))^p \right )^{1/p}$, and~$|x|_\infty:=\max_i \abs(x_i)$. For the~$\ell_1$, $\ell_2$, and~$\ell_\infty$ norms
there exist  simple closed-form expressions for the induced matrix norms and matrix measures (see Table~\ref{table:lp_norms}) making them  particularly useful for  contraction
analysis (see, e.g.~\cite{LI_WANG_STAB}).

The choice of norm can have a significant effect on the ability to establish contraction, and there is growing interest in developing contraction criteria beyond the classical \(\ell_1\), \(\ell_2\), and \(\ell_\infty\) norms. In particular, norms adapted to the geometry or structural properties of the underlying system can yield less conservative contraction conditions and reveal stability properties that are not readily captured by standard norms \cite{sontag_cotraction_tutorial,bullo_noneuclidean,bullo_pairings_SICON}.

Here, we consider the map  $|\cdot|_*:\R^n\to\R_{\geq0 }$ defined by
\be\label{eq:defnorm}
|x|_* :=
\max_{\varnothing\ne S\subseteq\{1,\dots,n\}}
\left|\sum_{i\in S}x_i\right|.
\end{equation}
 It is straightforward to verify that $|\cdot|_*$ satisfies the three properties of a norm, namely,  absolute homogeneity,   positive definiteness,  
and the triangle inequality.
We refer to \eqref{eq:defnorm} as the \emph{maximum subset-sum norm}.

\begin{table*}[t]
\centering
  \[
\begin{array}{|c|c|c|}
\hline
\text{Vector norm} & \text{Induced matrix norm} & \text{Induced matrix measure} \\ \hline

|x|_1=\sum_{i=1}^n \abs(x_i ) 
&
\|A\|_1=\max_{j} \sum_{i=1}^n \abs(a_{ij})
&
\mu_1(A)=\max_{j}\left(a_{jj}+\sum_{i\neq j}\abs(a_{ij})\right)
\\ \hline

|x|_2=\left(\sum_{i=1}^n \abs^2(x_i) \right)^{1/2}
&
\|A\|_2=\sqrt{\lambda_{\max}(A^{\top}A)}
&
\mu_2(A)=\lambda_{\max}\!\left(\frac{A+A^{\top}}{2}\right)
\\ \hline

|x|_{\infty}=\max_i \abs(x_i)
&
\|A\|_{\infty}=\max_{i} \sum_{j=1}^n \abs(a_{ij})
&
\mu_{\infty}(A)=\max_{i}\left(a_{ii}+\sum_{j\neq i}\abs(a_{ij})\right)
\\ \hline
\end{array} 
\]
\caption{$\ell_p$ norms,   induced matrix norms, and induced  matrix measures for~$p=1,2,\infty$.}\label{table:lp_norms}
\end{table*}

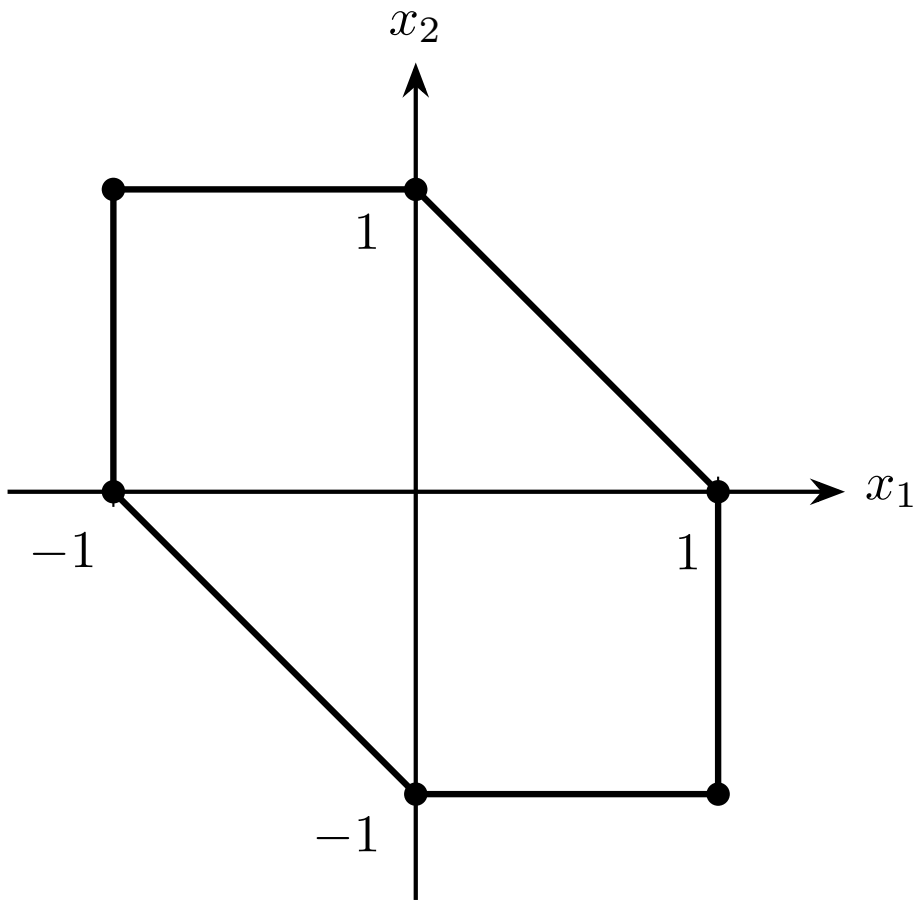
\begin{figure}[ht]
\centering
\begin{tikzpicture}[scale=2.0,>=Stealth]
  \fill[white!10] (1,0)--(0,1)--(-1,1)--(-1,0)--(0,-1)--(1,-1)--cycle;
  \draw[black!65!black,very thick]
    (1,0)--(0,1)--(-1,1)--(-1,0)--(0,-1)--(1,-1)--cycle;

  \draw[->,thick] (-1.35,0)--(1.42,0) node[right] {$x_1$};
  \draw[->,thick] (0,-1.35)--(0,1.42) node[above] {$x_2$};

  \foreach \x/\y in {1/0,0/1,-1/1,-1/0,0/-1,1/-1} {
    \fill[black!65!black] (\x,\y) circle (1.1pt);
  }
\foreach \x in {-1,1} {
    \draw (\x,-0.05)--(\x,0.05);
    \node[below=17pt, left=1pt,fill=white, inner sep=2pt]
        at (\x,-.2) {$\x$};
}

\foreach \y in {-1,1} {
    \draw (-0.025,\y)--(0.025,\y);
    \node[left=5pt, fill=white, inner sep=1.5pt]
        at (0,\y-0.14) {$\y$};
}
\end{tikzpicture}
\caption{Unit ball of the norm $|\cdot|_*$ in $\R^2$.}
\label{fig:unit-ball-n2}
\end{figure}

\begin{Example}
    Consider the case $n=2$.
    Then \eqref{eq:defnorm} gives 
$|x|_* =
\max \{|x_1|,|x_2|, |x_1+ x_2| \}$.
The unit ball in this norm is then 
\[
   \left\{x \in \R^2:
  |x_1|\leq 1,\; |x_2|\leq 1,\; 
  |x_1+x_2|\leq 1\right\}.
\]
This  is a  hexagon with vertices:
\begin{align*}
&\begin{bmatrix} 1& 0 \end{bmatrix}^\top,\;
\begin{bmatrix} 0& 1 \end{bmatrix}^\top,\;
\begin{bmatrix} -1& 1 \end{bmatrix}^\top,\\
&
\begin{bmatrix} -1& 0 \end{bmatrix}^\top,\;
\begin{bmatrix} 0& -1 \end{bmatrix}^\top,\;
\begin{bmatrix} 1& -1 \end{bmatrix}^\top
\end{align*}
(see Fig. \ref{fig:unit-ball-n2}).
\end{Example}

Let $\mu_* $ denote the matrix measure induced by the norm $|\cdot|_*$, that is,
 \[
\mu_*(A):=\lim_{\varepsilon\to 0^+}\frac{\|I_n+\varepsilon A  \|_* -1}{\varepsilon} .
\]

where $\|\cdot\|_*$ is the induced matrix norm.

The present work is motivated by the role of orthant-monotonic norms in stability analysis and their relation to additive \(D\)-stability, studied in \cite{ofiradditivestab}. Here, our focus is on developing explicit and computationally tractable tools for contraction analysis with respect to a particular orthant-monotonic norm. Beyond the resulting matrix-measure formula, we investigate its isometries, diagonal scalings, and interaction with rank-one perturbations, and demonstrate how these properties can be used in the analysis of contraction in nonlinear systems.

The main contributions of this paper include the following: 

1) We derive an explicit expression for the induced matrix norm and, more importantly, a closed-form expression for the induced matrix measure \(\mu_*(A)\). The latter involves only \(n^2\) expressions, each requiring at most \(O(n)\) operations. This yields a necessary and sufficient algebraic test for contraction that can be verified  in \(O(n^3)\) operations.

2) We characterize all linear isometries of the maximum subset-sum norm and use this characterization to construct classes of contractive matrices. We also derive an explicit formula for the matrix measure induced by arbitrary nonsingular diagonal scalings. In particular, we show that signed diagonal scalings can establish contraction in cases where no positive diagonal scaling can do so.

3) We derive an exact expression for the matrix measure of rank-one perturbations of the form \(M-b\mathbf 1_n^\top\). This leads to a necessary and sufficient condition for contraction and identifies a strict cut-dominance condition that determines whether sufficiently strong uniform rank-one damping can achieve contraction.

4) We establish a non-expansiveness result for rank-one perturbations of Metzler matrices. In particular, if \(A\) is Metzler and \(A\mathbf 1_n\leq-\delta\mathbf 1_n\), then
\[
\mu_*(A^\top-b\mathbf 1_n^\top)\leq-\delta
\]
for every \(b\in\R^n_{\geq 0}\). We use this result to establish contraction for a nonlinear system with a common aggregate feedback signal.

5) We provide linear and nonlinear examples demonstrating the advantages of the maximum subset-sum norm over absolute norms. In particular, we construct, for every dimension \(n\geq3\), a cyclic matrix for which \(\mu_*(A)<0\), whereas \(\mu_1(A)\), \(\mu_2(A)\), and \(\mu_\infty(A)\) are all positive. We also present nonlinear examples for which contraction can be established with respect to the maximum subset-sum norm but not with respect to any absolute norm, including the three-dimensional Goodwin gene-regulation model.

The remainder of this paper  is organized as follows. The next section  
describes our main results. Section \ref{sec:application} describes several applications including contraction analysis in a 3D Goodwin model. 
The final section concludes, and describes several directions for further research.

We use standard notation. 
Vectors [matrices] are denoted by small [capital] letters.
The non-negative [positive] orthant in~$\R^n$ is~$\R^n_{\geq 0}:=\{x\in\R^n : x_i\geq 0 ,i=1,\dots,n\}$
[$\R^n_{> 0}:=\{x\in\R^n : x_i >  0 ,i=1,\dots,n\}$].
The vector of all ones in $\R^{n}$ is $1_n$.
For a matrix~$A\in\R^{n\times m}$, $\abs(A)$ is the 
matrix whose entries  are the absolute values of~$a_{ij}$ for all~$i,j$.
A matrix~$A\in\R^{n\times n}$ is called Hurwitz if every eigenvalue of~$A$ has a negative real part. It is called Metzler if all its off-diagonal entries are nonnegative. 
For two matrices $A,B\in\R^{n\times m}$, we write~$A\leq B$ if~$a_{ij}\leq b_{ij}$ for all~$i,j$. 
We use~$I_n$ to denote the~$n\times n$ identity matrix. A matrix is called sign-diagonal if it is diagonal and  each diagonal entry is either~$1$ or~$-1$. 
The set of~$n\times n$ positive [non-negative] diagonal matrices, that is, 
diagonal matrices with positive [non-negative] diagonal entries 
is denoted by~$\mathbb D^n_{>0}$ [$\mathbb D^n_{\geq 0}$].

We will use the fact that a  matrix measure
is sub-additive, i.e.~$\mu(A+B)\leq \mu(A)+\mu(B)$ for any~$A,B\in\R^{n\times n}$.
Also,
\be \label{eq:addedbound}
s(A)\leq
\mu(A) \leq \|A\|,
\ee
where~$s(A)$ denotes the largest real part of all
 the eigenvalues of~$A$, so~$\mu(A)<0$ implies that~$A$ is Hurwitz. 
 Another useful property is 
\be\label{eq:mat_measure_I}
 \mu(A+cI_n)=\mu(A)+ c  \text{ for any } A\in\R^{n\times n}, c\in\R, 
 \ee
see e.g.~\cite{vid_desoer}.

\section{Main Results}

We begin by analyzing several  properties of the norm  defined in~\eqref{eq:defnorm}.

\subsection{An equivalent representation}
The next result provides an alternative and useful representation of the maximum subset-sum norm.

\begin{Lemma}\label{lem:altermustar}
For any $x\in\R ^n$ we have    \be\label{eq:upstar}
    |x|_* :  = \max \left \{  \sum_{i=1}^n \max \{x_i,0\},  \sum_{i=1}^n \max\{-x_i,0\}   \right  \} .
    \ee 
 \end{Lemma}

\begin{proof} Fix $x\in\R^n$. 
    Let $\varnothing\ne H\subseteq\{1,\dots,n\}$    be a set that attains the maximum in \eqref{eq:defnorm}, that is,
\be\label{eq:defbett}
|x|_*=
\left|\sum_{i\in H}x_i\right| = 
\max_{\varnothing\ne S\subseteq\{1,\dots,n\}}
\left|\sum_{i\in S}x_i\right|.
\ee
This implies that there cannot be indexes $i,j\in H$ such that $x_i>0$ and $x_j<0$. We consider two cases. 
    
    \noindent 
    Case 1:  For every $i \in H$,  we have $x_i \geq 0$. 
    Then \eqref{eq:defbett} implies that
    all the other entries of $x$ must be  nonpositive, so,
    \[
\max\{x_i,0\}=\begin{cases}
x_i,& i\in H,\\
0,& i\not \in H,
\end{cases}
    \]
and
 \[
\max\{-x_i,0\}=\begin{cases}
0,& i\in H,\\
-x_i,& i\not \in H.
\end{cases}
    \]
    Thus, $a: =\sum _{i=1}^n \max\{ x_i,0\}  =\sum_{i\in H} x_i $, $b: = \sum _{i=1}^n \max\{ -x_i,0\}  =-\sum_{i\not \in H}  x_i $, and \eqref{eq:defbett}  gives~$a\geq b$. 
    Thus,  \eqref{eq:upstar} holds. 

    \noindent   Case 2:   For every $i \in H$,  we have $x_i \leq 0$. 
    A similar argument shows that in this case  also \eqref{eq:upstar} holds. 
\end{proof}

 \begin{Corollary}
    Fix $x\in \R^n$. 
    Define the augmented vector $y\in \R^{n+1}$ by
    $
    y: =\begin{bmatrix}
    x^\top & 1_n ^\top x
\end{bmatrix}^\top.
    $
    Then 
    \[
    |x|_*=\frac1{2}|y|_1.
    \]
\end{Corollary}
In other words, on  the restricted   zero-sum hyperplane,
$|x|_*=\frac1{2}|x|_1$.

\begin{proof}
      Fix $x\in \R^n$. 
  Since $|x|_*$ is invariant to permutations, we may assume that
  \[
  x_1\leq \dots \leq x_k\leq 0 \leq x_{k+1}\leq\dots\leq x_n.
  \] 
  Eq. \eqref{eq:upstar}
 gives
 $|x|_*   = \max\{a,b\},
 $
 with 
 $a: = x_{k+1} +\dots +x_{n}$ and 
 $b: = -x_{1} -\dots -x_{k}$.
 Note that~$ 1_n ^\top x=a-b$.
   If $a\geq b$ then $|x|_*   =a$, whereas 
   \[
   |y|_1   = -x_{1} -\dots -x_{k} + x_{k+1} +\dots +x_{n} + \abs(1_n^\top x)= 2a.
   \]
   If $a< b$ then $|x|_*   = b $, whereas 
   \[
   |y|_1   = -x_{1} -\dots -x_{k} + x_{k+1} +\dots +x_{n} + \abs(1_n^\top x)= 2b,
   \] 
   and this completes the proof.
\end{proof}

\subsection{Orthant-monotonicity and its implications}

Recall that a   
   norm~$|\cdot| : \R^n \to \R_{\geq 0}$ is called~\emph{monotonic} if for any~$x,y\in\R^n$ we have 
\[
\abs(x_i)\leq \abs(y_i) \text{  for all } i \implies |x| \le |y|. 
\]

A   norm~$|\cdot| : \R^n \to \R_{\geq 0}$ is  called~\emph{absolute} if  
\[
|x| = | \abs(x) |  \text{ for any } x\in\R^n,
\]
  where~$\abs(x):=\begin{bmatrix}
      \abs(x_1)&\dots&\abs(x_n)
  \end{bmatrix}^\top$. 
In other words, an absolute norm depends only on the absolute values of the vector entries. 

  It is well-known that a vector norm is monotonic if and only if it is absolute~\cite{Bauer1961_mono_norms}.    
  For example, for any $p\in[1,\infty]$     the~$\ell_p$ norm is absolute and thus monotonic. Furthermore, if~$D\in\R^{n\times n}$ is diagonal and non-singular 
  then the scaled norm~$|x|_{p,D}:=|D x|_{p}$ is an absolute (and thus monotonic)  norm,  and the induced matrix measure is~$\mu_{p,D}(A)=\mu_p (DAD^{-1})$. 

The norm $|\cdot|_*$ is not monotonic. Indeed, for $n=2$  we have
\[
1=
|\begin{bmatrix}
    1\\ -1
\end{bmatrix}  |_*
\not = 
|\begin{bmatrix}
    1\\1
\end{bmatrix}   |_*
= 2,
\]
    so the norm is not absolute and thus not monotonic. 

Recall that a norm~$|\cdot| : \R^n \to \R_{\geq 0}$ is   
 called  \emph{orthant-monotonic} 
if for any~$x,y\in\R^n$ we have
  \[
  x_i y_i \ge 0 \text{ and }   |x_i| \le |y_i|  
 \text{ for all } i \implies  |x| \le |y|.
 \]
By definition, every monotonic norm is orthant-monotonic, but not vice-versa.

Orthant-monotonic norms have found  
 applications in
 approximation theory~\cite{orthant_mono_and_linear_programs},
 sparse optimization~\cite{Chancelier2021CapraConvex,chancelier2022orthantstrictlymonotonicnormsgeneralized},  norm-induced preferences in economic theory~\cite{Gershkov2020MonoNormsVoting}, and stability theory~\cite{ofiradditivestab}.

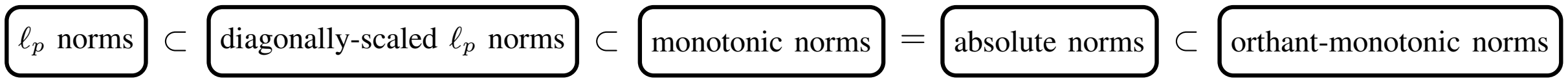
\begin{figure*}[t]
\begin{center}
 \begin{tikzpicture}[
  set/.style={rectangle, rounded corners, draw=black, very thick, minimum height=2em, text centered, font=\small, fill=white!20},
  ]

  \node[set] (Lp) {$\ell_p$ norms};
  \node[ right=0.02cm of Lp]   {$\subset$};
  \node[set, right=0.6cm of Lp] (DLP) {diagonally-scaled $\ell_p$  norms};
    \node[ right=0.02cm of DLP]   {$\subset$};
  \node[set, right=0.6cm of DLP] (M) {monotonic norms};
  \node[ right=0.02cm of M] (M) {$=$};
  \node[set, right=0.02cm of M] (Abs) {absolute norms};
  \node[ right=0.02cm of Abs]   {$\subset$};
  \node[set, right=0.6cm of Abs] (OM) {orthant-monotonic norms};
\end{tikzpicture}
\end{center}\caption{Relations between several norm classes. The symbol~$\subset$ denotes strict inclusion.
}\label{fig:rela}
\end{figure*}

\begin{Lemma}
    The norm $|\cdot|_*$ is orthant-monotonic.
\end{Lemma}
\begin{proof}
    The proof  uses the equivalent expression for $|\cdot|_*$  in \eqref{eq:upstar}.
    Fix $x,y\in\R^n$ such that 
$x_i y_i \ge 0$     and  $\abs (x_i) \le \abs(y_i)$  for all $ i$.  Then 
\[
\sum_{i=1}^n \max \{x_i,0\} \leq \sum_{i=1}^n \max \{y_i,0\}, 
\] 
and
\[
\sum_{i=1}^n \max\{-x_i,0\}\leq \sum_{i=1}^n \max\{-y_i,0\}.
\]
Now \eqref{eq:upstar} 
     gives $|x|_* \leq |y|_*$.
\end{proof}
Fig. \ref{fig:rela} summarizes the relations between  several classes of   norms. 
From here on we say that an induced matrix norm or matrix measure is monotonic [orthant-monotonic] if the original norm is monotonic [orthant-monotonic].  

\begin{Remark}\label{rem:diagstab}
Let $\mathbb D^n_{\geq 0}$ denote the set of $n\times n$ diagonal matrices with nonnegative entries. 
   Recall that a matrix measure 
$\mu:\R^{n\times n}\to\R$
is called admissible if $\mu(-D)\leq 0 $ for any
$D\in \mathbb D^n_{\geq 0}$~\cite{Wang2001DiffusionDrivenInstability}.
  This can be used to analyze an important stability notion. Indeed, if $\mu:\R^{n\times n}\to\R$
is  admissible 
then using the sub-additivity of matrix measures gives 
\[
\mu(A-D)\leq \mu(A)+\mu(-D)\leq \mu (A),
\]
for any $A\in\R ^{n\times n} $ and any~$D \in\mathbb D^n_{\geq0 }$.  In particular, if $\mu(A)<0$ then~$\mu ( A-D)<0  $ for any~$D\in \mathbb D^n_{\geq0 }$, so in particular~$A-D$ is Hurwitz for any $D\in \mathbb D^n_{\geq0 }$. This property is called $D$-additive stability (see e.g. \cite{Unifying_Matrix_Stability_2019}), and has found   applications in the stability analysis of continuous-time 
reaction-diffusion models 
(see, e.g.,~\cite{GE2009736} and the references therein). 
 
The recent paper \cite{ofiradditivestab}    proved that if~$\mu:\R^{n\times n}\to\R$ is a matrix measure
then the  following four conditions are equivalent: 
\begin{enumerate}
    \item \label{item:induced-orth_mono} $\mu$ is   orthant-monotonic;
    \item \label{item:admm} $\mu$ is admissible;
    \item \label{item:max_dii_on_D_NONNEGA}   $\mu$ satisfies 
    \[
    \mu(D)=\max_i\{d_{ii}\} \text { for any diagonal matrix } D\in  \R^{n\times n}; 
    \] 
    \item \label{item:nega_on_A}
    there exists a matrix~$A\in\R^{n\times n}$ such that~$\mu(A-D)<0$ for all~$D\in\mathbb D^n_{\geq 0}$.
\end{enumerate}
 We conclude that all these conditions hold in particular for the matrix measure $\mu _*$.
\end{Remark}

 \subsection{Unit ball}
Let $e^1,\dots, e^n$ denote the standard basis in $\R^n$.
 For 
  a nonempty set $ S\subseteq\{1,\dots,n\}
$,  let
\[
1_S:=\sum_{i \in S } e^i ,
\]
 Then we can rewrite 
 \eqref{eq:defnorm} as
\begin{equation}
  \label{eq:norm-subset}
  |x|_*:=\max_{\emptyset\ne S\subseteq\{1,\ldots,n\}}
  |1_S^\top  x|.
\end{equation}
It follows that the unit ball of $|\cdot|_*$ is the \emph{polytope}
\[
  B_* = \left\{x\in\R^n:
  | 1_S^\top  x | \leq 1 
  \text{ for every nonempty set }S\subseteq\{1,\ldots,n\}
  \right\}.
\]

The next result provides an alternative and useful expression for the unit ball. We use $1_n$ to denote the vector in $\R^n$ with all entries one.
\begin{Lemma}\label{lemma:anotherunitball}
Let
     \be\label{eq:another_unit_ball}
  C_* : = \left\{x\in\R^n : x=p-q, \; p,q\geq 0,\;
        1_n^\top p\leq 1,\; 1_n^\top  q\leq 1\right\}.
\ee
Then $C_*=B_*$.
\end{Lemma}

\begin{proof}
Suppose that $x\in C_*$.  Fix a nonempty set $S\subseteq\{1,\ldots,n\}$.
Then 
\begin{align*}
    1^\top_S x  &= 1^\top_S p  - 1^\top_S q \\&\leq 1 -1_S ^\top q \\& \leq 1.
\end{align*}
    A similar  argument shows that~$ - 1^\top_S x\leq 1 $. We conclude that~$x\in B_*$, so $C_*\subseteq B_*$.

To prove the converse implications, fix~$x\in B_*$, so~$|1_S^\top x|\leq 1 $ for any nonempty set~$S$.
Define~$p \in\R^n$ by $p_i:=x_i$ if~$x_i>0$ and $p_i=0$, otherwise.
Define~$q \in\R^n$ by $q_i:=-x_i$ if~$x_i\leq 0$ and $q_i=0$, otherwise.
Then $x=p-q$, $p,q\geq 0$, and~$1_n^\top p,1_n^\top q \leq 1$, so $x\in C_*$. We conclude that~$B_*\subseteq C_*$.
\end{proof}

\subsection{Dual norm}
\begin{Lemma}
Let $ |\cdot|_{*,\mathrm{dual}} : \R^n\to \R_{\geq 0} $ denote the 
      dual norm of $|\cdot|_*$. Then 
\begin{align}\label{eq:dual-norm}
  |y|_{*,\mathrm{dual}}
  &=\max\left\{0,\max_j y_j\right\}
   +\max\left\{0,-\min_j y_j\right\} \nonumber\\
   &=\max\{0,y_1,\dots, y_n \} -\min\{0,y_1,\dots, y_n \}.
\end{align}
\end{Lemma}

In other words,  $ |y|_{*,\mathrm{dual}}
 $ is the length of the smallest interval in $\R$ that contains all the scalars~$0,y_1,\dots, y_n$.

\begin{proof}
Fix $y\in\R^n$. Using the representation of the unit ball of $|\cdot|_*$ in Lemma~\ref{lemma:anotherunitball} gives  
\begin{align*}\label{eq:expdual}
  \max_{x\in B_*}y^\top x
  &=\max_{\substack{p\geq0\\ 1_n^\top p\leq1}}y^ \top p
    +\max_{\substack{q\geq0\\1_n^\top q\leq1}}(-y)^\top q , 
\end{align*}
and this proves the first equation in \eqref{eq:dual-norm}. The second equality is immediate.
\end{proof}

Note   that if we remove the pinned zeros in \eqref{eq:dual-norm}
then we get the \emph{span seminorm} $\text{sp}:\R^n\to \R_{\geq 0 }$ defined by
\be\label{eq:defsp}
\text{sp}(y):= \max_j y_j - \min_j y_j .
\ee
This seminorm (also called the oscillation seminorm and the variation seminorm) 
is often used  in the analysis of Markov chains and consensus algorithms~\cite{Seneta2006,DePasquale2024seminorms}. 

\subsection{Induced matrix norm}

 The next result provides an explicit expression for the induced matrix norm~$  \|A\|_*:=  \max_{|x|_*\leq 1}|Ax|_*$.
For $A\in\R^{n\times n}$ and a nonempty set $S\subseteq \{1,\dots,n\}$, define the vector  
\[
  r(S):=A^ \top 1_S , 
\]
and let $r _{j}(S)$ denote  its $j$th entry, that is,
  $r _{j}(S) =  \sum_{i\in S} a_{ij} $.

\begin{Proposition}[Explicit formula for the induced matrix norm]
\label{prop:induced-norm}
For any $A\in\R^{n\times n}$, we have 
\begin{align}\label{eq:induced-explicit}
  \|A\|_* &=
  \max_{\emptyset\ne S\subseteq\{1,\ldots,n\}}
  \left \{ 
    \max\{0,\max_{1\leq j\leq n}r_{j}(S)\}
  \right . \nonumber \\&+ \left .
    \max\{0,-\min_{1\leq j\leq n}r_{j}(S)\}
  \right \} .
\end{align}
\end{Proposition}

\begin{proof} 
Note that  
\begin{align*}
  \|A\|_*
  &=\max_{|x|_*\leq 1}|Ax|_*\\
  &=\max_{x\in B_*}\max_{S\ne\emptyset}|1_S^\top Ax|\\
  &=\max_{S\ne\emptyset}\max_{x\in B_*}
      |(r(S) )^\top x|,\\
  &=\max_{S\ne\emptyset}\max_{x\in B_*}
      (r(S) )^\top x, 
\end{align*}
where the last equation follows from the central symmetry of $B_*$. 
Using Lemma \ref{lemma:anotherunitball}
gives \eqref{eq:induced-explicit}.
\end{proof}

\begin{Corollary}[Induced matrix norm for diagonal matrices]
\label{cor:diagonal-induced}
If $D=\operatorname{diag}(d_1,\ldots,d_n)$  then
$r(S)=D  1_S =\sum_{i\in S} d_i e^i $. Combining
this with~\eqref{eq:induced-explicit} gives 
\begin{equation}\label{eq:diagonal-induced}
  \|D\|_* = \max\{0,\max_i d_i\}
                   +\max\{0,-\min_i d_i\}.
\end{equation}
In particular, if $D\in \mathbb D_{\geq0}$ or $-D \in \mathbb D_{\geq0}$, then
$\|D\|_* = \max_i \abs(d_i )$. For a diagonal matrix with entries of both signs,
the  induced matrix norm is the sum of the largest positive entry and the largest
absolute value of a negative entry.
\end{Corollary}

\subsection{Closed-form formulas for $\mu_*$}
One reason for the usefulness of matrix measures induced by (diagonally-scaled) $\ell _p$ norms, with  $p\in\{1,2,\infty\}$, is that there exist closed-form expressions  for the measures. Our next goal is derive a closed-form
expression for $\mestar$.

For a nonempty set $S\subseteq\{1,\ldots,n\}$, define the positive face
\begin{equation}
  \label{eq:face-definition}
  F_S:=\left\{x\in B_*:1_S^\top  x=1\right\}.
\end{equation}

\begin{Proposition}
    [Explicit description of   positive faces]
  \label{prop:faces}
  Fix a  nonempty set $S\subseteq\{1,\ldots,n\}$. Then~$F_S$
 is the set of vectors $x \in \R^n$ satisfying the following four properties:
 \begin{enumerate}
     \item 
      $x_i\geq 0$  for every $i\in S$,
      \item 
      $x_i\leq 0$ for every $i\notin S$,
      \item 
      $\sum_{i\in S}x_i=1$,\item $\sum_{i\notin S}|x_i|\leq 1$.
      \end{enumerate}
\end{Proposition}

\begin{proof}
  Suppose   that $x\in F_S$. Then \eqref{eq:face-definition}
 gives 
  \[
    1=\sum_{i\in S}x_i
    \leq\sum_{i\in S}\max\{x_i,0\}
    \leq\sum_{i=1}^n \max\{x_i,0\}
    \leq 1,
  \]
  where the last inequality follows from the fact that $x\in B_*$. 
  We conclude that
  \[
    1=\sum_{i\in S}x_i
     = \sum_{i\in S}\max\{x_i,0\}
    =\sum_{i=1}^n \max\{x_i,0\}. 
  \]
  This implies that 
  $x_i\geq0$ for any $i\in S$, and $x_i\leq0$ for any $i\notin S$.
  Also, $\sum_{i\in S}x_i=1$ by the definition of $F_S$, and
  \[
    \sum_{i\notin S} |x_i| 
    =\sum_{i=1}^n \max\{-x_i,0\}
    \leq1.
  \]
  This proves that if $x\in F_S $ then it satisfies the four properties in the proposition. 

  To prove the converse implication, assume  that $x$ satisfies the four properties in the proposition. Then
  \begin{align*}
      \sum_{i=1}^n \max\{x_i,0\}=\sum_{i\in S}x_i=1,
   \end{align*} and  
   \begin{align*}
         \sum_{i=1}^n \max\{-x_i,0\}=\sum_{i\notin S}|x_i|\leq1.
  \end{align*}
  Eq. \eqref{eq:upstar} implies that $x\in B_*$, and $1_S^\top x=1$. Thus $x\in F_S$.
\end{proof}

The description in Prop. \ref{prop:faces}
has a simple geometric interpretation. On $F_S$, the entries of the vector  indexed
by~$S$ form a nonnegative vector on the unit simplex. The remaining coordinates are
nonpositive and have total absolute value at most one. For example, for $n =3$ and $S=\{1,2\}$, we have 
\[
  F_{\{1,2\}}=
  \left\{
 x\in\R^3:
  x_1,x_2\geq0,\; x_1+x_2=1,\; -1\leq x_3\leq0
  \right\}.
\]

  Since the unit ball of $|\cdot|_*$ is described by the
finitely many linear inequalities $|1_S^ \top x | \leq1$, the standard formula for the
matrix measure of a polyhedral norm gives
\begin{equation}
  \label{eq:measure-face-formula}
  \mu_*(A)=
  \max_{\emptyset\ne S\subseteq\{1,\ldots,n\}}
  \max_{x\in F_S}1_S^\top Ax.
\end{equation}
The reduction to maximization over  positive faces only is justified by central symmetry: the contribution
from the face $1_S^\top x=-1$ is transformed into that from $1_S^\top x=1$ by replacing
$x$ with~$-x$.

\begin{Theorem}[First explicit formula for the induced matrix measure]
  \label{prop:explicit-measure}
  For every $A\in\R^{n\times n}$, we have
  \begin{equation}
    \label{eq:explicit-measure}
    \mu_*(A)=
    \max_{\emptyset\ne S\subseteq\{1,\ldots,n\}}
    \left\{
      \max_{i\in S}r_{ i}(S)
      +\max_{j\not \in S}\left\{0, (-r_{j}(S))\right\}
    \right\} , 
  \end{equation}
  where for $S=\{1,\ldots,n\}$, the second term in the brackets is understood to be zero.
\end{Theorem}

Note that this reduces the  continuous optimization over the faces of a polytope  in \eqref{eq:measure-face-formula}
to a finite
calculation involving 
$2^n-1$ nonempty subsets.

\begin{proof}
  Fix a nonempty set $S\subseteq\{1,\ldots,n\}$. 
Consider the term   
$ \max_{x\in F_S}1_S^\top Ax$
  in \eqref
  {eq:measure-face-formula}.
By Prop.~\ref{prop:faces},  this term is 
   equivalent to 
  \[
    \max\left\{
      \sum_{i\in S}r_{i}(S)x_i+
      \sum_{j\notin S}r_{j}(S)x_j 
    \right\}.
  \]
  over  the following constraints: 
  \begin{align*}
   x_i&\geq 0 \text{ for } i\in S, \\
    x_j &\leq 0 \text{ for }j\notin S, \\ 
    \sum_{i\in S}x_i&=1,\\
    \sum_{j\notin S} |x_j| &\leq 1.
  \end{align*}
  Importantly, the variables indexed by $S$ and those indexed by its complement are subject to
  independent constraints, so the maximum is the sum of two separate maxima. 
  For the first term, the variables $x_i$, $i\in S$, are nonnegative and sum to one, so
  \[
    \max\left\{\sum_{i\in S}r_{i}(S)x_i \right\}
    =\max_{i\in S}r_{i}(S).
  \]
  For the second term, let $y_j:=-x_j\geq0$ for $j\notin S$. Then the constraints are $y_j\geq0$ and~$\sum_{j\notin S}y_j\leq1$, so 
  \begin{align*}
   \max\left\{
      \sum_{j\notin S}r_{j}(S)x_j 
    \right\}& =
     \max\left\{-\sum_{j\notin S}r_{j} (S) y_j \right\}
    \\&=\max\left\{0,\max_{j\notin S}(-r_{j}(S) )\right\}.
  \end{align*}
  Adding the two expressions and taking the maximum over all nonempty $S$ in
  \eqref{eq:measure-face-formula} proves \eqref{eq:explicit-measure}.
\end{proof}

 \begin{Example}
     Consider the case $n=2$ and the matrix 
     \be\label{eq:A2times2}
     A = \begin{bmatrix}
         -1& -2\\
         0 & -1
     \end{bmatrix}.
     \ee
     To calculate $\mestar(A)$ using \eqref{eq:explicit-measure}, consider all the possible sets $S$:
     \begin{enumerate}
         \item Suppose that $S= \{1\}$. Then $r(S)=A^\top e^1  
         =\begin{bmatrix}
             -1& -2
         \end{bmatrix}^\top$
         so
         \[
         r_1(S)+\max\{0,-r_2(S) \}= 1. 
         \]
           \item Suppose that $S= \{2\}$. Then
         $r(S)=A^\top e^2  
         =\begin{bmatrix}
             0& -1
         \end{bmatrix}^\top$
         so
         \[
         r_2(S)+\max\{0,-r_1(S) \}=-1 . 
         \]
          \item Suppose that $S= \{1,2\}$. Then
         $r(S)=A^\top(e^1+ e^2)  
         =\begin{bmatrix}
             -1 &-3 
         \end{bmatrix}^\top$
         so
         \[
         r_1(S)=-1 . 
         \]
        \end{enumerate}
 We conclude that $\mestar(A)=\max\{1,-1,-1 \}=1$.
\end{Example}

The next result allows to determine $\mu_*$ without  optimization over subsets $S$.  
For $z\in\R$, let~$(z)^+ :=\max\{0,z\}$. 

\begin{Theorem}[Second explicit formula for the induced matrix measure]
\label{thm:pairwise-formula2}
For every $A \in\R^{n\times n}$ we have 
\begin{equation}
  \mestar(A)=\max\left\{
  \alpha(A) ,\beta(A)
  \right\}, 
\label{eq:closed-formula2}
\end{equation}
where
\be\label{eq:defalphaA}
\alpha(A):= \max_{1\le i\le n}
       \left \{ a_{ii}+\sum_{k\ne i}(a_{ki})^+\right \},
\ee
and
\[
\beta(A):=    \max_{i\ne j}
       \left \{ a_{ii}-a_{ij}
       +\sum_{k\ne i,j}(a_{ki}-a_{kj})^+\right \}.
\]
\end{Theorem}
     
Thus, although \eqref{eq:explicit-measure}  involves $2^n-1$
nonempty subsets, the matrix measure can be evaluated by checking only
$n+n(n-1)=n^2$ expressions, and the computation of each     expression requires at most $O(n)$
operations.

\begin{proof} 
First note that we can rewrite \eqref{eq:explicit-measure} 
as
\be\label{eq:forcut}
\mestar(A) = \max\left \{ \max_{i\in S}  r_{i}(S),  \max_{i\in S,\; j\notin S} (r_{ i}(S) -r_{j }(S))\right  \}  .
\ee
    Consider the term $ \max_{i\in S}  r_{i}(S)= \max_{i\in S}    \sum_{k\in S} a_{ki} $. The index $i$ must appear in $S$.    
Every other index $k$
``helps'' exactly when $a_{ki} > 0$, so $\max_{i\in S}  r_{i}(S) =\alpha(A)$. A similar argument gives that
$ \max_{i\in S,\; j\notin S} (r_{ i}(S) -r_{j }(S))=\beta(A)$. This proves~\eqref{eq:closed-formula2}.
\end{proof}

\begin{Remark}\label{rem:offdiag}
The term $\alpha(A)$  is the maximum over column sums of $A$, with off diagonal terms taken as $(a_{ki})^+=\max\{0,a_{ki}\}$. This resembles the matrix measure $\mu_1$
 which is the maximum over column sums, with off diagonal terms  taken  as  $\abs(a_{ki}) $
 (see Table \ref{table:lp_norms}).
 This suggests that $\mu_*$ 
may be more adequate for systems with inhibitory interactions, as these correspond to negative off-diagonal entries in the Jacobian (but of course $\mustar(A)$ depends also on $\beta(A)$).
 \end{Remark}

\begin{Remark}
Note that the term   $\beta= \max_{i\in S,\; j\notin S} (r_{ i}(S) -r_{j }(S)) $   satisfies $\beta <0
$ if and only if 
\[
\sum_{k\in S}a_{ki}
<
\sum_{k\in S}a_{kj}
\]
 for every $ i\ne j$
   and every $S$   satisfying 
   $i\in S$, $j\notin S$.
We refer to  this condition as the 
\emph{strict cut-dominance condition}.

Note that $\alpha(A)$ controls the aggregate effect of individual columns, whereas $\beta(A)$ controls the relative effects of pairs of columns across every possible partition of the variables.
\end{Remark}

\begin{Example}\label{exa:alpha_beta_n=2}
     Consider  the    case $n=2$.
     Then 
     \[
     \alpha(A)=\max\{  a_{11}+(a_{21})^+, a_{22}+(a_{12} )^+ \},
     \]
     and
     \[
     \beta(A)=\max\{  a_{11}-a_{12}, a_{22}-a_{21}   \}.  
     \]    
     For the particular case of the  matrix $A$ 
     in \eqref{eq:A2times2} this gives~$
\alpha(A) =-1,  
$
and~$ \beta(A) = 1$, 
so~$\mestar(A)=1$.
\end{Example}

Remark \ref{rem:offdiag} suggests that $\mu_*$ may not be more useful than 
$\mu_1$  in proving contraction for Metzler matrices.
The next result shows that this is indeed so. 

\begin{Proposition}
    If $A$ is Metzler then $\mu_*(A) =\mu_1(A)$.
\end{Proposition}
\begin{proof}
Since $a_{ki}\geq 0$ for any $k\not = i $, we have $\alpha(A)=\mu_1(A)$. It is thus sufficient to show that~$\beta(A)\leq \mu_1(A)$. To show this, note that for any 
${i\ne j}$, we have 
\begin{align*}
a_{ii}-a_{ij}
       +\sum_{k\ne i,j}(a_{ki}-a_{kj})^+
       &\leq 
      a_{ii} +\sum_{k\ne i,j}a_{ki},
\end{align*}
where we used the fact that $a_{ij}$, $a_{ki}$, and $a_{kj}$
are nonnegative. Thus,
\[
a_{ii}-a_{ij}
       +\sum_{k\ne i,j}(a_{ki}-a_{kj})^+
       \leq 
      a_{ii} +\sum_{k\ne i}a_{ki} =\mu_1(A),
\]
and this completes the proof. 
\end{proof}
  Thus, the potential advantage of the maximum subset-sum norm arises in systems with mixed-sign interactions.

The next result gives a necessary and sufficient condition for negativity of  $\mestar(A)$.

\begin{Corollary}[Explicit   test for contraction]
\label{cor:negativity-test}
Fix  $A \in\R^{n\times n}$. Then 
\[
  \mestar(A)<0
\]
if and only if the following two conditions hold: 
\begin{align}
 - a_{ii}&  > \sum_{k\ne i}(a_{ki})^+ 
        \text{ for all } i=1,\ldots,n, \label{eq:neg-test-one}
       \end{align}
       and
   \begin{align}    
  a_{ij} -a_{ii} &>\sum_{k\ne i,j}(a_{ki}-a_{kj})^+ 
    \text{ for all } i\ne j. \label{eq:neg-test-two}
\end{align}
\end{Corollary}
The proof follows immediately from \eqref{eq:closed-formula2}.

Note that \eqref{eq:neg-test-one} implies that if $\mestar(A)<0$ then $a_{ii}<0$ for all $i$.    Indeed, it is known that if~$ \mu(A)<0
$ for some  orthant-monotonic matrix measure~$\mu $ then every diagonal entry of~$A$ must be negative \cite{ofiradditivestab}.

The next step is to characterize  classes of matrices such that~$\mestar(A)<0$ for any $A$ in such a class. Furthermore, we give below several examples where 
$\mestar(A)<0$, yet
\be \label{eq:obsta}
\mu (A)>0 \text{ for \emph{any} monotonic  matrix measure } \mu . 
\ee
We begin with a simple condition guaranteeing \eqref{eq:obsta}.

\begin{Lemma}\label{lemma:obstacle}
    Fix $A\in\R^{n\times n}$. Suppose that there exist
    sign-diagonal matrices $D_1,\dots,D_k$ and scalars $c_1,\dots , c_k \in (0,1)$, with $\sum_{i=1}^k c_i=1$, such that the matrix 
    \[
    B:=\sum_{i=1}^k c_i D_i A D_i 
    \]
    has a real and positive eigenvalue. Then \eqref{eq:obsta} holds. 
\end{Lemma}
\begin{proof}
Since $\mu $ is induced by a monotonic (and thus absolute) norm, we have $\mu(DAD)=\mu(DAD^{-1})=\mu(A)$ for any sign-diagonal matrix $D$. Since matrix measures are convex,
\[
\mu(B)\leq\sum_{i=1}^k c_i \mu(D_i A D_i )=\sum_{i=1}^k c_i \mu( A )  =\mu(A). 
   \]
Let $r$ be the real positive eigenvalue of $B$. Then using \eqref{eq:addedbound} 
gives $0<r\leq \mu(B) \leq \mu(A)$. We conclude that $\mu(A)>0$ for any monotonic matrix measure $\mu$. 
\end{proof}

\subsection{Isometries and contraction}
We say that $Q\in\R^{n\times n}$ is a (linear)  isometry of the 
norm $|\cdot|_*$  
if $|Qx|_*=
|x|_*$ for all $x \in\R^{n}$.
\begin{Proposition}\label{prop:alpha}
If $
A=c_1 Q-c_2 I_n$, with $Q$ an isometry and 
$ \abs( c_1) <c_2$ then
\[
\mestar(A)\leq \abs(c_1)-c_2<0.
\]
\end{Proposition}

\begin{proof}
  For any  $h\in \R$, we have 
\[
I_n+hA=(1-c_2 h)I_n+c_1 hQ.
\]
For any sufficiently small \(h>0\) this gives 
\begin{align*}
\|I_n+hA\|_*
&\leq (1- c_2 h)  +\abs(c_1) h\\
&=1+(\abs(c_1)- c_2)h, 
\end{align*}
and using the definition of $\mestar$ completes the
proof.
\end{proof}

The  norm $|\cdot|_*$ admits nontrivial linear isometries that are not Euclidean orthogonal transformations.
Importantly,  it is possible to explicitly  characterize all the isometries. 

\begin{Proposition}\label{prop:iso}
 Let $\mathbb S_k$ denote the set of $k!$ permutations on~$\R^k$.
For any $\pi \in \mathbb  S_{n+1}$, 
define~$R_{\pi}:\R^{n} \to \R^{n}$ 
by
\[
R_{\pi}(y):=\begin{bmatrix}
     z_{\pi(1)}- z_{\pi(0)} & \dots &    z_{\pi(n)}- z_{\pi(0)} 
  \end{bmatrix}^\top,
  \]
    where $z:=\begin{bmatrix}
    0 & y_1 & \dots &y_n
\end{bmatrix}^\top
$.  Then the set of 
isometries of 
$|\cdot|_{*}
  $ is      
 \[
  \{\pm R_{\pi} ^\top: \pi \in \mathbb  S_{n+1} \}. 
  \]
\end{Proposition}
This implies in particular 
that  the number of distinct isometries is $2(n+1)!$.

\begin{proof}
Ref. \cite{ISOofPoly2011}
  studied  isometries of  the seminorm $ \text{sp}(\cdot)$ (see~\eqref{eq:defsp})
on the quotient space $\R^{n+1}/
\text{span}\{1_{n+1}\}$.
On this space, $\text{sp}$ is a norm. It is easy to see that any permutation~$\pi
\in \mathbb S_{n+1} $  is an isometry,  and that the mapping $y\to -y$ is an isometry. 
Ref. \cite{ISOofPoly2011}
showed that the set of  all isometries is exactly
\[
\{\pm \pi : \pi \in \mathbb  S_{n+1} \}.
\]
Now, define the linear map $T:\R^{n} \to \R^{n+1}$
$ $ by $T(x):=
\begin{bmatrix}
    0 & x_1 & \dots &x_n
\end{bmatrix}^\top$. Then
\[
  |y|_{*,\mathrm{dual}}
  =\text{sp}(T(y)) \text{ for any } y\in\R^n.
\]
It follows that isometries of 
$|\cdot|_{*,\mathrm{dual}}
  $ are     
  isometries of $\text{sp}$ on the quotient space, identified by setting one coordinate to zero.
  Therefore, the set of isometries of 
$|\cdot|_{*,\mathrm{dual}}
  $ is
  \[
  \{\pm R_{\pi} : \pi \in \mathbb  S_{n+1} \},
  \]
  where
  \be\label{eq:eqiR}
  R_{\pi}(y)=\begin{bmatrix}
     z_{\pi(1)}- z_{\pi(0)} & \dots &    z_{\pi(n)}- z_{\pi(0)} 
  \end{bmatrix}^\top,
  \ee
  with $z:=T(y)$.
The subtraction  here
puts the permuted vector back into our chosen coordinate representation of the quotient space. Using duality completes  the proof.
\end{proof}

\begin{Example}
    Consider the case $n=2$. The set of permutations in $\mathbb  S_3$ is
    \begin{align*}
    P_1&=I_3,\; 
P_2=
\begin{bmatrix}
0&1&0\\
1&0&0\\
0&0&1
\end{bmatrix},\;
P_3=
\begin{bmatrix}
0&0&1\\
0&1&0\\
1&0&0
\end{bmatrix}, \;
\\
P_4&=
\begin{bmatrix}
1&0&0\\
0&0&1\\
0&1&0
\end{bmatrix}, \;
P_5=
\begin{bmatrix}
0&1&0\\
0&0&1\\
1&0&0
\end{bmatrix},\;
P_6=
\begin{bmatrix}
0&0&1\\
1&0&0\\
0&1&0
\end{bmatrix}.
\end{align*}
The corresponding permutations in \eqref{eq:eqiR} are 
(in matrix form):
\begin{align*}
R_1&=I_2,\; 
R_2=\begin{bmatrix}
    -1&0\\-1 &1
\end{bmatrix},\;
R_3=\begin{bmatrix}
   1& -1\\0&-1 
\end{bmatrix},\;
R_4=\begin{bmatrix}
   0& 1\\1&0 
\end{bmatrix},\\ 
R_5&=\begin{bmatrix}
   -1&  1\\-1&0 
\end{bmatrix},\;
R_6=\begin{bmatrix}
   0&-1\\1&-1 
\end{bmatrix}.
\end{align*}
We conclude that the set of isometries is exactly 
\[
\{\pm R_1^\top,\dots,\pm R_6^\top\}.
\]
\end{Example}

Combining Props. \ref{prop:alpha} and \ref{prop:iso} allows   
to construct classes of matrices that are contractive wrt~$\mestar$. The next example demonstrates this.

\begin{Example}\label{exa:49}
Consider the case $n=3$. Let $\pi \in \mathbb S_4$ be the permutation 
defined by 
\[
\pi(0)=2,\;
\pi(1)=0,\;
\pi(2)=3,\;
\pi(3)=1.
\]
For $y\in \R^3$, 
$T(y)=
\begin{bmatrix}
    0 & y_1 &  y_2 &y_3
\end{bmatrix}^\top$, 
so
\[
R_\pi(y)=\begin{bmatrix}
    0-y_2&y_3- y_2& y_1 -y_2
\end{bmatrix}^\top
\]
or, in matrix form, 
\be\label{eq:matform}
R_\pi=
\begin{pmatrix}
0&-1&0\\
0&-1&1\\
1&-1&0
\end{pmatrix}.
\ee
We conclude that $R_\pi^\top$
and  $ -R_\pi^\top$
are isometries of 
$|\cdot|_{*}$, and thus for any $
A=c_1  R_\pi ^\top -c_2 I_3$, with~$\abs(  c_1 ) <c_2$,  we have
\[
\mestar(A)\leq \abs(c_1 ) -c_2<0.
\]
For example, the matrix
\be\label{eq:mata49}
A=-49  R_\pi ^\top -50 I_3
=\begin{bmatrix}
-50&0&-{49}\\
{49}&-1&{49}\\
0&-49&-50
\end{bmatrix}
\ee
satisfies $\mestar(A)\leq 49 -50=-1$. 
(In fact, $R_\pi$ has eigenvalues $-1,\pm \ii$, so 
$
-1=s(A)\leq \mestar(A),
$  and thus  $\mestar(A) =-1$.)
\end{Example}

\subsection{Contraction for matrices of the form $M-b 1_n^\top$}
\label{sec:rank-one-class}
We now show that 
Eq. \eqref{eq:closed-formula2} gives a particularly simple characterization of~$\mestar(A) $ 
for a
rank-one perturbation of the form $A=M-b 1_n^\top$.

\begin{Proposition}
    [Rank-one perturbations]
\label{prop:rank-one}
Fix $M\in\R^{n\times n}$ and $b\in\R^n$.
Define
\begin{align}
  \eta_i&:=b_i-m_{ii}
       -\sum_{k\ne i}(m_{ki}-b_k)^+,
       &&i=1,\ldots,n, \label{eq:eta-def}\\
  \delta_{ij}&:=m_{ij}-m_{ii}
       -\sum_{k\ne i,j}(m_{ki}-m_{kj})^+,
       &&i\ne j. \label{equat:delta-def}
\end{align}
Then 
\begin{equation}
  \mestar(M-b 1_n^\top)
  =-\min\left\{\min_i\eta_i,\;\min_{i\ne j}\delta_{ij}\right\}.
\label{eq:rank-one-measure}
\end{equation}
In particular,
\[
  \mestar(M-b1_n^\top)<0
 \]
 if and only if all the $\eta_i$s and $\delta_{ij}$s are positive. 
\end{Proposition}

\begin{proof}
The entries of $A=M-b1_n^\top$ are $a_{ij}=m_{ij}-b_i$.
Thus, 
\[
  a_{ii}+\sum_{k\ne i}(a_{ki})^+
  =m_{ii}-b_i+\sum_{k\ne i}(m_{ki}-b_k)^+
  =-\eta_i.
\]
and 
\begin{align*}
  a_{ii}-a_{ij}+\sum_{k\ne i,j}(a_{ki}-a_{kj})^+
  &=m_{ii}-m_{ij}
    +\sum_{k\ne i,j}(m_{ki}-m_{kj})^+\\
  &=-\delta_{ij}.
\end{align*}
Substituting this in \eqref{eq:closed-formula2} completes the proof. 
\end{proof}

The inequalities on the $\delta_{ij}$s 
admit the following equivalent interpretation: $\delta_{ij}>0
  $ if and only if 
\begin{align*} 
\sum_{k\in S}m_{ki}<\sum_{k\in S}m_{kj} \;\; 
\forall S\subseteq\{1,\ldots,n\}
  \text{ such that }i\in S,\ j\notin S.
\end{align*}
We refer to this 
as a \emph{strict cut-dominance condition}.

\begin{Example}
Consider  again the matrix $A$ in \eqref{eq:mata49}. This can be written as 
 $A = M-b 1_n ^\top$, where
\[
 M=\begin{pmatrix}
 -1 &49 &0\\
 49  &-1 &49 \\
 49 &0&-1 
 \end{pmatrix},
\quad  b=\begin{pmatrix}49 \\0\\  49\end{pmatrix}.
\]
A direct calculation gives
$\eta_i=1 $ for   $i=1,2,3$, and $\min_{i\ne j}\delta_{ij}=1 $.
Prop.~\ref{prop:rank-one}   yields
$\mestar(A )=-1 $.
\end{Example}

An important feature of Prop.~\ref{prop:rank-one} is that the quantities
$\delta_{ij}$ do not depend on the vector~$b$.  Thus, modifying  $M$ using 
the rank-one damping~$b 1_n^\top$ may  improve the inequalities involving~$\eta_i$, but it has no effect on the  $\delta_{ij}$s.

\begin{Corollary}[Sufficiently strong uniform rank-one damping]
\label{cor:uniform-rank-one}
There exists $\beta>0$ such that
\[
  \mestar(M-\beta 1_n 1_n^\top)<0
\]
if and only if $\delta_{ij}>0$ for every $i\ne j$.
In particular, if all the strict cut-dominance inequalities hold, then
any
\[
  \beta>\max\left\{0,\max_{i,j}m_{ij}\right\}
\]
is sufficient.
\end{Corollary}

\begin{proof}
Necessity follows from Prop.~\ref{prop:rank-one}, since the
$\delta_{ij}$s
are independent of~$b$.  Conversely, take~$b=\beta 1_n$ with $\beta>\max\{0,\max_{i,j}m_{ij}\}$.  Then
$(m_{ki}-b_{k} )^+=(m_{ki}-\beta)^+ =0$ for all $k,i$, and hence
$\eta_i=\beta-m_{ii}>0$.  Combining this with the fact that~$\delta_{ij}>0$
and using Prop.~\ref{prop:rank-one} completes the proof.
\end{proof}

 \subsection{Diagonal scaling}
 Recall that if $|\cdot|:\R^{n }\to \R_{\geq 0} $ is a norm, with induced matrix measure $\mu$, and $T\in \R^{n\times n}$ is nonsingular then 
$|x|_T: =|Tx|$ is also a norm with induced matrix measure $\mu(TAT^{-1})$.
Diagonally-scaled $\ell_p$
norms proved useful in  contraction analysis of 
  nonlinear systems (see  e.g.~\cite{RFM_entrain,entrain2011}). In this context, 
one may assume wlog
that the  scaling matrix~$D$ satisfies $D\in \mathbb D^n_{>0}$, as $\abs(-d_i x_i)=\abs(d_i x_i)$. 
In the case of~$|\cdot|_*$, which is not monotonic, the situation is different and we consider general diagonal scalings in the form $|x|_{*,D}: =|Dx|_* $, where $D=\diag(d_1,\dots,d_n)$, with all $d_i \not =0$. In other words, we allow both positive and negative diagonal entries. 
\begin{Corollary}\label{coro:tildealpha}
    For any $A\in\R^{n\times n}$ and $D=\diag(d_1,\dots,d_n)$, with all $d_i \not =0$, we have
    \[
    \mu_{*,D}(A)=\max\{\tilde \alpha,\tilde \beta\},
    \]
    where 
    \[
\tilde \alpha :=
\max_i\left\{
a_{ii}+
\sum_{k\ne i}
\left(\frac{d_k}{d_i}a_{ki}\right)^+
\right\},
\]
and
\[
\tilde \beta :=
\max_{i\ne j}\left\{
a_{ii}-\frac{d_i}{d_j}a_{ij}
+
\sum_{k\ne i,j}
\left(
\frac{d_k}{d_i}a_{ki}
-\frac{d_k}{d_j}a_{kj}
\right)^+
\right\}.
\]
\end{Corollary}

\begin{proof}
Recall that $\mu_{*,D}(A)=\mu_*(\tilde A)$, where $\tilde A:=DAD^{-1}$. The entries of~$\tilde A$ 
are~$\tilde a_{ij}=  \frac{d_i}{d_j}a_{ij}$. 
Using Thm.~\ref{thm:pairwise-formula2} completes the proof.
\end{proof}

The diagonally-scaled norm $|\cdot|_{*,D} $
remains orthant-monotonic, even when some~\(d_i\)s are negative. Indeed, 
pick~$ x, y \in\R^n$ such that~$x_iy_i \geq 0$ and~$\abs(x_i) \leq \abs(y_i)$
for all~$i$.  Then the same properties hold for the vectors~$\tilde x:=Dx$ 
and~$\tilde y:=Dy$. 

Diagonal scaling with general diagonal matrices
yield  two distinct mechanisms for improving the matrix measure:
(1)~Positive diagonal scaling re-weights the interactions; 
and (2)~Sign-indefinite diagonal scaling additionally changes the sign structure of the interactions.
This is important as it can substantially modify   terms in the form $(\cdot)^+$ in the expression for the matrix measure. The next example demonstrates this. 

\begin{Example}\label{exa:signeddiag}
Consider the matrix
\[
A=
\begin{bmatrix}
-2.01&-1&1\\
-1&-1.01&1\\
-1&0&-0.01
\end{bmatrix}.
\]
We claim that:
\begin{enumerate}
    \item \label{item3:signeddiag}
        For $\bar D:=\diag(1,1,-1)$ we have $\mu_{*,\bar D}(A)<0$;
    \item \label{item2:nopoisi}
        For any $D \in \mathbb D^3_{>0}$ and any $D \in \mathbb D^3_{<0}$, we have $\mu_{*,D}(A)>0$;
        \item      \label{item:nonomo}
     For any monotonic matrix measure $
    \mu$ we have $\mu(A)>0$.
\end{enumerate}

To prove \ref{item3:signeddiag}), note that  
\begin{align*}
B&:=\diag(1,1,-1)A\diag(1,1,-1)\\&=\begin{bmatrix}
   -2.01 &  -1&   -1\\
   -1&   -1.01   &-1\\
    1&      0   &-0.01
\end{bmatrix}.
\end{align*}
A direct calculation gives $\mestar(B)=-0.01$.

To prove \ref{item2:nopoisi}), first note that since $(cD)A(cD)^{-1} = DAD^{-1}$ for any $c\in\R\setminus\{0\}$, it is enough prove \ref{item2:nopoisi}) for   $D=\diag(1,d_2,d_3)$, with $ d_2,d_3>0$. 
Seeking a contradiction, assume that $\mu_{*,D}(A)\leq 0$ for such a $D$. 
Corollary    \ref{coro:tildealpha} gives~$
    \mu_{*,D}(A)=\max\{\tilde \alpha,\tilde \beta\},
    $
    where 
    \[
\tilde \alpha :=
\max_{1\leq i\leq 3}\left\{
a_{ii}+
\sum_{k\ne i}
\left(\frac{d_k}{d_i}a_{ki}\right)^+
\right\},
\]
and
\[
\tilde \beta :=
\max_{i\ne j}\left\{
a_{ii}-\frac{d_i}{d_j}a_{ij}
+
\sum_{k\ne i,j}
\left(
\frac{d_k}{d_i}a_{ki}
-\frac{d_k}{d_j}a_{kj}
\right)^+
\right\}.
\]
This implies in particular that
\[
0 \geq \tilde\alpha
\geq -0.01+\frac{1}{d_3}
+\frac{d_2}{d_3},
\]
and
\[
0\geq   
\tilde\beta\geq 
-1.01+{d_2}+{d_3}.
\]
 The first inequality  gives  
\[
{d_3}\geq 
100\left(1+{d_2}\right),
\]
whereas the second yields 
\[
{d_3}
\leq 
1.01-{d_2}.
\]
These two conditions give $d_2 <  0 $, and this contradiction
proves~\ref{item2:nopoisi}).

To prove \ref{item:nonomo}),     consider the sign-diagonal matrices
   $ 
        D_1: = \diag(1,1,-1 )$, $D_2 = \diag(-1,1,1 )$, 
    and let 
    \[
        C := \frac{2}{3}B + \frac{1}{6} D_1 B D_1 + \frac{1}{6} D_2 B D_2 = \frac1{3}\begin{bmatrix}
            -6.03 & -2 & -1 \\
            -2 & -3.03 & -2 \\
            1 & 0 & -0.03
        \end{bmatrix}.
    \]
   It may be verified that~$C$ has a real and  positive eigenvalue~$r$.
    By Lemma \ref{lemma:obstacle},        $\mu(B)>0$ for any monotonic matrix measure. By the definition of $B$, this implies that  
 $\mu(A)>0$ for any monotonic matrix measure.
 \end{Example}

 
\section{Applications}\label{sec:application}

\subsection{Contraction wrt $|\cdot|_* $ of a cyclic matrix}
For $n\geq 3$, consider the $n\times n $ cyclic  matrix
\begin{equation}\label{eq:Amat-goodwin}
A=
\begin{bmatrix}
-d_1&0&\cdots&0&-c_n\\
c_1&-d_2&\cdots&0&0\\
0&c_2&-d_3&\cdots&0\\
\vdots&&\ddots&\ddots&\vdots\\
0&\cdots&0&c_{n-1}&-d_n
\end{bmatrix}, \text { with }  c_i,d_i >0. 
\end{equation}
We now describe    a parameter family for which $\mestar(A)<0$,  yet $\muone(A)$, $\muinf(A)$, and $\mutwo(A)$ are all positive. 

We begin by computing $\mestar(A)$.
Applying Thm. \ref{thm:pairwise-formula2} 
gives
\be\label{eq:alphg}
\alpha(A)=
\max\left\{
c_1-d_1,\ldots,c_{n-1}-d_{n-1},-d_n
\right\}.  
\ee
To calculate $\beta(A)$, 
let
\[
B_{ij} : =a_{ii}-a_{ij}
+\sum_{k\ne i,j}(a_{ki}-a_{kj}) ^ +,
\qquad i\ne j.
\]
We consider three cases.

\noindent  \emph{Case I:} $j=n$, and $1\le i\le n-1$. Then
\begin{equation}\label{eq:Bij-case-II}
B_{in}=
\begin{cases}
 c_1+c_n-d_1, & i=1,\\[1mm]
 c_i+c_n-d_i, & 2\le i\le n-2,\\[1mm]
 c_n-d_{n-1}, & i=n-1.
\end{cases}
\end{equation}
The middle case is empty when $n=3$.

\noindent  \emph{Case II:} $i=n$, and $1\le j\le n-1$. Then 
\begin{equation}\label{eq:Bij-case-III}
B_{nj}=
\begin{cases}
-d_n, & 1\le j\le n-2,\\[1mm]
-d_n-c_{n-1}, & j=n-1.
\end{cases}
\end{equation}
 
\noindent \emph{Case III:} $1\le i,j\le n-1$, with $i\ne j$. In this case,
\begin{equation}\label{eq:Bij-case-I}
B_{ij}=
\begin{cases}
-d_i, & j=i+1,\\[1mm]
 c_i-c_{i-1}-d_i, & j=i-1,\\[1mm]
 c_i-d_i, & |i-j|\ge 2.
\end{cases}
\end{equation}
The first case applies for $1\le i\le n-2$, and the second for
$2\le i\le n-1$.

All the terms appearing in \eqref{eq:Bij-case-III} and in  \eqref{eq:Bij-case-I} 
  are smaller or equal to $\alpha(A)$ in \eqref{eq:alphg}. Therefore, 
\begin{align}\label{eq:mu-star-cyclic}
\mu_*(A)&=\max\{\alpha(A),\beta(A)\}\nonumber
\\&=\max\big\{
 c_1+c_n-d_1,\ldots,c_{n-2}+c_n-d_{n-2}, 
 \nonumber 
\\
& \;\;\;\;\;\;\;\;\;\;\;\;\max\{c_{n-1},c_n\}-d_{n-1},
 -d_n
\big\}.
\end{align} 
       
By Table \ref{table:lp_norms}, 
the  other three standard matrix measures are
\begin{align}
\muone(A)
&=
\max_{1\le j\le n}\{-d_j+c_j 
\},\label{eq:mu1-goodwin}\\
\muinf(A)
&= \max_{1\le i\le n}\{ -d_i+c_{i-1} \}, \text{ with } c_{0}:=c_{n},\label{eq:muinf-goodwin}\\
\mutwo(A)
&=\lambda_{\max}\!\left(\frac{A+A^\top}{2}\right).\label{eq:mu2-goodwin}
\end{align}

Choose parameters $c_{n}>0$, $\varepsilon\in(0,c_{n})$,  and $c_{1}$ large enough so that  
\begin{align}\label{eq:c1large}
c_{1}>\max\{ c_{n}+2\varepsilon,
  2 \sqrt{ (c_{1}+c_{n}+\varepsilon)(c_{n}+2\varepsilon) }    \}.
\end{align}
Set
\begin{align}\label{eq:candd-choice}
  c_2&=\cdots=c_{n-1}=\varepsilon, \nonumber\\
 d_1&=c_{1}+c_{n}+\varepsilon, \nonumber \\
 d_2&=\cdots=d_{n-1}=c_{n}+2\varepsilon, \\
 d_n&=\varepsilon.\nonumber
\end{align}
Substituting these values in \eqref{eq:mu-star-cyclic}   yields
\[
\mustar(A)=-\varepsilon < 0.
\]
On the other hand, \eqref{eq:mu1-goodwin} gives
$\muone(A)=c_{n}-\varepsilon>0.
$
For the infinity matrix measure, \eqref{eq:muinf-goodwin} gives
$\muinf(A)=c_{1}-c_{n}-2\varepsilon>0
$. 
It remains to consider $\mu_2(A)$.
The leading $2\times2$ principal submatrix of the symmetric part $(A+A^\top)/2$ is
\[
B:=
\begin{bmatrix}
-d_{1} & c_{1}/2\\
c_{1}/2& -d_{2}
\end{bmatrix}
=
\begin{bmatrix}
-(c_{1}+c_{n}+\varepsilon)&c_{1}/2\\
c_{1}/2&-(c_{n}+2\varepsilon)
\end{bmatrix}.
\]
By \eqref{eq:c1large},   $\det B<0$, so the symmetric matrix $B$ has a positive eigenvalue, and by the Rayleigh quotient characterization,
\[
\mutwo(A)=\lambda_{\max}\!\left(\frac{A+A^\top}{2}\right)
\geq \lambda_{\max}(B)>0.
\]
We obtain, for every $n\geq3$, a   parameter family for which 
\begin{equation}\label{eq:strict-comparison}
\mustar(A)<0<\min\{\muone(A),\mutwo(A),\muinf(A)\}.
\end{equation}
Thus, the maximum subset-sum norm provides a strict contraction certificate, whereas each of the three standard matrix measures fails to do so.

\subsection{Contraction of rank one perturbations of Metzler matrices}
As we saw above, if $A$ is  Metzler then $\mu_*(A)=\mu_1(A)$. 
However, the situation is different for 
rank one perturbations of Metzler matrices 
(that are not necessarily Metzler). Such matrices 
appear in several applications (see e.g.~\cite{simpson_diag_stab}), and it is important
to find  verifiable   conditions guaranteeing  contraction. 
The  next  result 
guarantees that certain rank-one perturbations of a Metzler matrix are   contracting  wrt $|\cdot|_*$.
\begin{Proposition}
    \label{prop:rank1}
    Let~$A \in \R^{n \times n}$ be a Metzler matrix  satisfying~$A1_n \le -\delta 1_n$, with~$\delta\geq 0$. 
    Then for any~$b \in \R_{\ge0}^n$, we have
    \begin{equation}
        \mu_*(A^\top -   b1_n^\top) \le -\delta .
    \end{equation}
\end{Proposition}
Thus, if $\delta>0$ then $A^\top -   b1_n^\top$ is contractive wrt $|\cdot|_*$.

\begin{proof} 
Fix $x\in \R^ n$.
Let $m:=\min\{0,x_1,\dots, x_n\}$, 
 $M:=\max\{0,x_1,\dots, x_n\}$, and
recall that~$ |x|_{*,\mathrm{dual}}
 $ is the length of the smallest interval in $\R$ that contains all the scalars $0,x_1,\dots, x_n$,
 that is,~$|x|_{*,\mathrm{dual}}=M-m$.
 We first assume that $\delta=0$. 
Since \(A\) is Metzler and \(A1_n\leq0\), the matrix
\[
P:=I_n+hA
\]
is nonnegative and has row sums no larger than one
for  any sufficiently small \(h>0\). 
Consequently, every entry of \(Px\)  is a convex combination of the entries of \(x\) and zero.
Now choose~\(h>0\) sufficiently small such  that,
in addition, $
h 1_n^ \top b\leq1$.
Define
\[
c:=h b^\top x=\sum_{i= 1}^ n  hb_ix_i+
(1-h 1_n^\top b)0.
\]
Since \(b\geq0\),
 \(c\) is a convex combination of \(0,x_1,\ldots,x_n\), and therefore
$
m\leq c\leq M.
$
Let
\[
y:=(I_n+hA-h 1_n b^\top)x.
\]
Every entry $ y_i $ of \(y\) belongs to the translated interval
$[m-c,M-c]$.
This interval also contains~$0$ because \(c\in[m,M]\). It follows that
\[
\begin{aligned}
\|y\|_{*,\mathrm{dual}}
&\leq (M-c)-(m-c)\\
&=M-m\\
&=\|x\|_{*,\mathrm{dual}}.
\end{aligned}
\]
Thus, 
$
\|I_n+h(A-1_n b^\top)\|_{*,\mathrm{dual}}\leq1
$
for all sufficiently small \(h>0\), and this  gives 
\be\label{eq:whate}
\mu_{*,\mathrm{dual}}(A-1_n b^\top)\leq0.
\ee
Recall that we assumed that $\delta=0$. Now assume $\delta\geq 0$.
Applying~\eqref{eq:whate} to  $A+\delta I_n$ gives
\[
\mu_{*,\mathrm{dual}}(A+\delta I_n-1_n b^\top)\leq0,
\]
and using \eqref{eq:mat_measure_I} gives
$\mu_{*,\mathrm{dual}}(A -1_n b^\top)\leq -\delta. 
$
Applying duality completes the proof. 
 \end{proof}

\begin{Example}\label{exa:rnak1}
Consider the Metzler matrix
\begin{equation}
        A := \begin{bmatrix}
            -1 & 0 & 1 \\
            0 & 0 & 0 \\
            0 & 0 & 0 
        \end{bmatrix}-0.01 I_3.
    \end{equation}
    Note that $A1_3=(-0.01) 1_3$. 
    Let~$b = \begin{bmatrix} 1 & 1 & 0 \end{bmatrix}^\top$. Then   
    $B:=A ^\top- b {1}_3 ^\top=\begin{bmatrix}
            -2.01 & -1 & -1 \\
            -1 & -1.01 & -1 \\
            1 & 0 & -0.01
        \end{bmatrix}
    $.   
    Prop. \ref{prop:rank1} implies that  
    \begin{equation}
        \mu_*( B)  \leq  -0.01 . 
    \end{equation}
 We      already showed in Example \ref{exa:signeddiag} that        $\mu(B)>0$ for any monotonic matrix measure $\mu$. 
\end{Example}

As an application of Prop. \ref{prop:rank1} to a nonlinear control system, consider
\be\label{eq:broadcat}
\dot x(t)=A^\top x(t)-b\varphi(1_n^\top x(t))+u(t).
\ee
This may describe a   network of agents that communicate  via the interconnection matrix $A^\top $, and also share  a common aggregate signal, that  is processed by the scalar  nonlinear function $\phi$, and then broadcast   according to the vector \(b\). Also,  the $i$th  agent is affected by a control $u_i$. 

Assume that $\varphi$ is $C^1$.
The Jacobian of the vector field is
\[
J(x)=A^\top-b\varphi'(1_n^\top x)1_n^\top. 
\]
If   \(A\)  is Metzler,
$
A 1_n\le-\delta1_n$, $b\ge0$,
and \(\varphi'\ge0\) then    Prop. \ref{prop:rank1}    gives
\[
\mu_*(J(x))\le-\delta
\text{ for all } x, 
\]
so the nonlinear
system is contractive wrt $|\cdot|_*$ if $\delta > 0$. 

\begin{figure}[t]
\centering
  \includegraphics[scale=0.6]{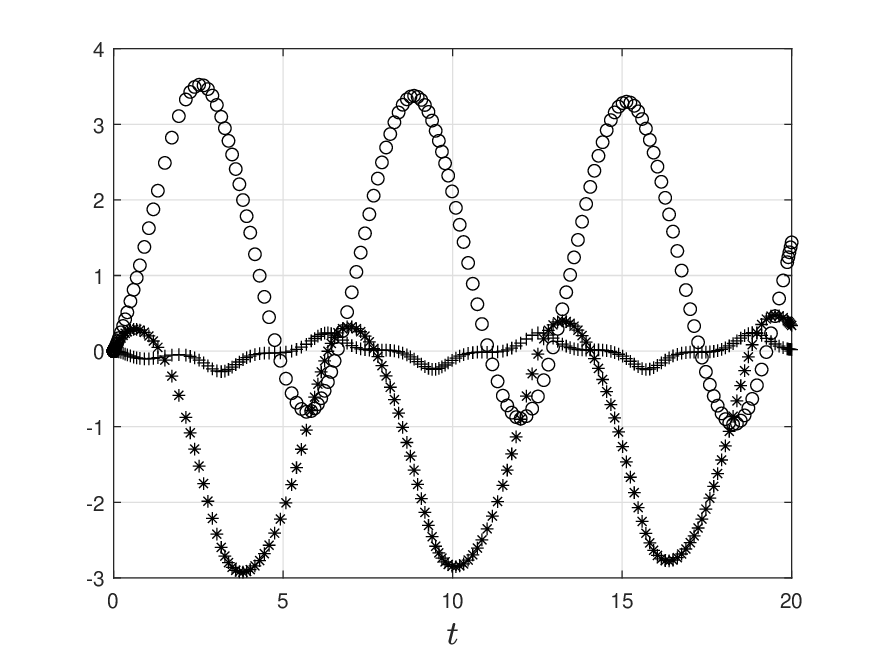}
  \caption{A trajectory $x_1(t)$ (marked by $+$),
  $x_2(t)$ (marked by $*$), and 
  $x_3(t)$ (marked by $0$)
of \eqref{eq:broadcat} emanating from $x(0)=0$ as a function of $t$.  } 
  \label{fig:peri}
\end{figure}

As a specific numerical example, 
  consider \eqref{eq:broadcat} with $n=3$, $A$ and $b$ as in Example~\ref{exa:rnak1}, 
and~$
\varphi(s)=\tanh(s).
$
Then the system is contractive wrt $|\cdot|_*$  implying that for any $T$-periodic input $u$   it admits a unique $T$-periodic solution that is globally exponentially stable. Fig. \ref{fig:peri} depicts the solution of the system for $x(0)=0$ and $u(t)=\begin{bmatrix}
    \sin(t)& \cos(t)& 2\sin(t+(1/2))\end{bmatrix}^\top $, which is $T$-periodic with $T =2\pi$. It may be seen that the solution converges to a $2\pi$-periodic solution. Arguing as in Example \ref{exa:rnak1} implies that no diagonally-scaled $\ell_p$ norm can   be used to deduce contraction.

We now give several more examples of nonlinear dynamical systems that are contractive wrt~$|\cdot|_*$.

\subsection{A nonlinear system with diagonal nonlinearities}

Consider the nonlinear system
\be\label{eq:nonlidiag}
\dot x =A x + \phi(x) ,
\ee
where 
  $  \phi(x)=\begin{bmatrix}
  \phi_1(x_1) & \dots & \phi_n(x_n)
  \end{bmatrix}^\top.
$
We
assume that the dynamics admits    a convex forward invariant state space~$\Omega \subseteq \R^n$, and that $\phi$ is $C^1$.

\begin{Proposition}
If
\[
\mestar(A) +\max_i  \phi_i'(x_i) \leq -\eta<0
\text{ for every } x\in\Omega 
\]
then  the system~\eqref{eq:nonlidiag} is contractive wrt   $|\cdot|_*$.
\end{Proposition}

\begin{proof}
The Jacobian of the vector field in~\eqref{eq:nonlidiag} is~$J(x) =A + D(x)$, where~$D(x):= \diag(\phi'_1(x_1),\dots, \phi_n'(x_n))$.
By sub-additivity of matrix measures, $\mu_*(J(x) ) \leq \mestar(A)+\mestar( D(x)) $. 
Since~$\mestar$ is orthant-monotonic, using Remark~\ref{rem:diagstab} gives  
\begin{align*}
\mestar(J(x))&\leq \mestar(A)+\max_i \phi'_i(x_i)\\
                &\leq  -\eta , 
\end{align*}
and this completes  the proof. 
\end{proof}

\begin{figure}[t]
\centering
  \includegraphics[scale=0.6]{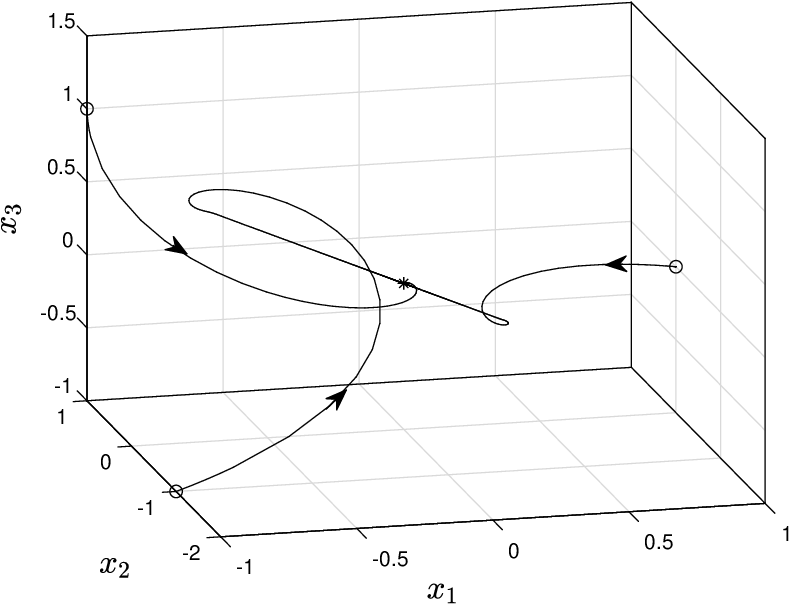}
  \caption{Three trajectories of the system in Example \ref{exa:diag3}. Initial conditions are marked with $0$, and the equilibrium at the origin is marked by $*$. } 
  \label{fig:diag}
\end{figure}

\begin{Example}
    \label{exa:diag3}
As  a specific example, consider \eqref{eq:nonlidiag} 
with~$n=3$,
\begin{equation}\label{eq:A}
A=
\begin{bmatrix}
-50&0&-{49}\\
{49}&-1&{49}\\
0&-49&-50
\end{bmatrix} , 
\end{equation}
 and $\phi_i(s)=k_i\bigl( \arctan( s)-s\bigr)$ for~$i=1,2,3$, with~$k_i>0$. Note that 
\[
 \phi'_i(s) =
-k_i\frac{s^2}{1+s^2}\leq 0, \text { for all }s \in \R.
\]
As we saw in Example \ref{exa:49}, $\mestar(A) \leq -1 $. 
We conclude that the nonlinear system is contractive wrt the norm $|\cdot|_*$. 
Since $0$  is an equilibrium of the nonlinear system, this implies that~$0$ is globally exponentially stable. 
Fig.~\ref{fig:diag} depicts three  trajectories of the system with~$k_i=1$ for all~$i$ emanating from arbitrarily chosen initial conditions. It may be seen that all the trajectories  converge to the origin. 

It was also shown in \cite{ofiradditivestab} that for  
     any monotonic   matrix measure $\mu:\R^{3\times 3}\to\R$ we have~$\mu(A) > 0$. In fact, the argument there shows that for any such norm we have~$\mu(A) > 0.4266$. (All numerical values in this paper are to 4-order accuracy.) Since $\phi'(0)=0$ this implies that for any  monotonic   matrix measure we have~$\mu(J(0)) >0$, so it is not possible to prove (infinitesimal) contraction of this system for any monotonic norm (including any diagonally scaled 
     $\ell_p$ norm).   
\end{Example}

\subsection{  3D Goodwin gene-regulation model}
\label{sec:goodwin-example}

We next consider contraction wrt $|\cdot|_*$ in a classical nonlinear model from mathematical biology suggested by B. C. Goodwin~\cite{GOODWIN1965425}.
The   model describes a chain of  biochemical  reactions ending with a negative feedback from the last reaction  back to the first one. 
This model received considerable attention in    systems biology, see e.g.~\cite{gonze2021,Woller_2014_3D_Goodwin} and the many references therein.

The negative feedback generates a Jacobian with mixed-signs and, in fact, the Jacobian has the sign structure of
the matrix~\eqref{eq:Amat-goodwin}. 
We consider the case of a 3D model with the negative feedback modeled using a Hill function 
(see e.g. \cite{behind_hill_function}): 
\begin{equation}
\begin{aligned}
  \dot X&=k_1\frac{K^h}{K^h+Z^h}-k_2X,\\
  \dot Y&=k_3X-k_4Y,\\
  \dot Z&=k_5Y-k_6Z,
\end{aligned}
\label{eq:goodwin-model}
\end{equation}
with $K,k_i>0$ and $h>1$.
The nonnegative orthant $\R^3_{\geq 0}$ is forward invariant. 
\begin{Corollary}
Define    $
  \rho:=\left(\frac{h-1}{h+1}\right)^{1/h}
$, and 
$\overline\gamma:
  =  \frac{h k_1 \rho^{h-1}}{K(1+\rho^h)^2}$. If
\[  
 \eta:= -  \max\left\{
    -k_2+k_3+\bar \gamma,\;
    -k_4+k_5,\;
    -k_6,\;
    -k_4+\bar \gamma
  \right\}>0
\]
then  system \eqref{eq:goodwin-model} is contractive wrt $|\cdot|_*$ with   $\mestar(J(X,Y,Z)) \leq -\eta<0$.
\end{Corollary}

\begin{proof}
Let
\[
  \gamma(Z):=
  -\frac{d}{dZ}\left(k_1\frac{K^h}{K^h+Z^h}\right)
  =\frac{h k_1K^h Z^{h-1}}{(K^h+Z^h)^2} .
\]
Then the  Jacobian of the vector field  in \eqref{eq:goodwin-model}
is
\begin{equation}
  J(X,Y,Z)=
  \begin{pmatrix}
    -k_2&0&-\gamma(Z)\\
    k_3&-k_4&0\\
    0&k_5&-k_6
  \end{pmatrix}.
  \label{eq:goodwin-jacobian}
\end{equation}
Applying Thm. \ref{thm:pairwise-formula2}
 gives  
\begin{align}
  \mestar(J(X,Y,Z))=
  \max & \left\{
    -k_2+k_3+\gamma(Z),\;
    -k_4+k_5,  \right .\nonumber\\
    & \left . 
    -k_6,\;
    -k_4+\gamma(Z)
  \right\}.
\label{eq:goodwin-measure}
\end{align}
A derivation shows that for  $h>1$ the function $\gamma$ is upper bounded on $[0,\infty)$, with  
\begin{equation}
  \sup_{Z\geq0}\gamma(Z)
  =\overline\gamma.
  \label{eq:goodwin-gamma-bound}
\end{equation}
Combining this with  \eqref{eq:goodwin-measure}   completes the proof.
\end{proof}

\begin{Example}
As a specific  numerical example, consider \eqref{eq:goodwin-model} with   parameter values
\begin{align}
  K&=1,\; h=2,\;
  k_1=1,\;
  k_2=2,\; k_3={13}/{10},\;
  k_4=1, \nonumber \\
  k_5&=9/{10},\; k_6=10^{-2}.
  \label{eq:goodwin-parameters}
\end{align}
Then    $
  \rho=\left(\frac{1}{3}\right)^{1/2}
$,  
$\overline\gamma:
  =  \frac{2  \rho
  }{(1+\rho^2)^2}$, and 
\begin{align*}
\eta&= -  \max\left\{
    -2+(13/10)+\bar \gamma,\;
    -1+(9/10),\;
    -10^ {-2},\;
    -1+\bar \gamma
  \right\}\\&= 10^ {-2},
\end{align*}
so the system is contractive wrt $|\cdot|_*$. 
For this set of parameters the system admits an equilibrium in $\R^3_{\geq 0}$
and contraction implies that this equilibrium is globally exponentially  stable.

We now show that  for this set of parameter values the system is not (infinitesimally) contractive wrt   any absolute norm (including any diagonally-scaled $\ell_p$ norm). Note that~$  \gamma(\frac1{\sqrt3})=\frac{3\sqrt3}{8}$,
so \eqref{eq:goodwin-jacobian} gives
\begin{equation}
 A:= J(X,Y,\frac1{\sqrt3})=
  \begin{pmatrix}
    -2&0&-{3\sqrt3}/{8}\\
    13/10&-1&0\\
    0&9/10&-10^{-2}
  \end{pmatrix}.
\end{equation}
Define the  sign diagonal  matrices
\begin{align*}
  D_1&:=\operatorname{diag}(1,-1,-1),\\
  D_2&:=\operatorname{diag}(-1,1,-1),\\
  D_3&:=\operatorname{diag}(-1,-1,1).
\end{align*}
A calculation gives
\[
  B:=\frac13\sum_{\ell=1}^3D_\ell AD_\ell
  =
  \begin{pmatrix}
    -2&0&{\sqrt3}/{8}\\
    -13/30&-1&0\\
    0&-3/10&-10^{-2}
  \end{pmatrix}.
\]
It is straightforward to verify that $B$ has a real and positive eigenvalue. 
 Lemma~\ref{lemma:obstacle} implies that~$\mu(A)>0$ for any monotonic matrix measure, so no monotonic norm can give contraction 
for~$J(X,Y,\frac1{\sqrt3})$.
\end{Example}

\section{Discussion}

The   maximum subset-sum norm $|\cdot|_*$ 
is   orthant-monotonic,
but not absolute.
We derived a  closed-form expression for its
 induced matrix measure $\mu_*$. This is based on two 
  simplifications. First, the geometry of the norm gives the
explicit face description in Prop. \ref{prop:faces}. Second, because the objective is linear
and the constraints on the coordinates in a set $S$ and in its complement are independent, the optimization
on each face can be performed exactly. 

 For an $n\times n$ matrix~$A$, the 
 expression for $\mu_*(A)$ yields a necessary and sufficient condition for contraction involving  \(n^2\) inequalities. The results also reveal an interesting distinction between matrices with nonnegative off-diagonal entries, for which  $\mu_*$ 
 coincides with the matrix measure  
 induced by the~\(\ell_1\) norm, and matrices with mixed-sign interactions, for which the maximum subset-sum norm can establish contraction even when no absolute norm can. We also  characterized 
  the norm's linear isometries,  and derived  results on rank-one perturbations. Several  examples of nonlinear systems, including the Goodwin gene-regulation model, demonstrate  the usefulness of the theoretical results. 

Several directions for further research are worth pursuing. The first is to further explore   signed diagonal scalings, and develop systematic methods for choosing a scaling that minimizes the induced matrix measure. Another is to identify other orthant-monotonic norms with tractable expressions for their induced matrix measures, and to extend the present results  to analyze contraction in 
additional nonlinear systems.

\subsection*{Acknowledgments}
The authors acknowledge the use of ChatGPT (OpenAI) for assistance with language editing, proofreading, and verifying some of the mathematical
proofs. 
We reviewed and edited the output as needed,
and take full responsibility for the content of the  article.

\bibliographystyle{IEEEtranS}
\bibliography{fullrefs}

@string{CDC53 = "{Proc.\ 53rd IEEE Conf. on Decision and Control}"}

@string{TAC="IEEE Trans.\ Automat.\ Control"}

@string{SCL="Systems Control Lett."}

@string{SIAM="SIAM J.\ Control Optim."}

@string{IEEE="Proc. IEEE"}

@string{PLOSCB="PLOS Computational Biology"}

@string{s="Submitted"}

@article{bullo_pairings_SICON,
author = {Proskurnikov, Anton V. and Bullo, Francesco},
title = {Regular Pairings for Nonquadratic {Lyapunov} Functions and Contraction Analysis},
journal = SIAM,
volume = {64},
number = {1},
pages = {496-521},
year = {2026},
doi = {10.1137/24M1689685},
}

@ARTICLE{bullo_noneuclidean,
  author={Davydov, Alexander and Jafarpour, Saber and Bullo, Francesco},
  journal=TAC, 
  title={{Non-Euclidean} Contraction Theory for Robust Nonlinear Stability}, 
  year={2022},
  volume={67},
  number={12},
  pages={6667-6681},
  doi={10.1109/TAC.2022.3183966}}

@ARTICLE{billo_seperation_contraction,
       author = {{Gokhale}, Anand and {Proskurnikov}, Anton V. and {Kawano}, Yu and {Bullo}, Francesco},
        title = "{A Nonlinear Separation Principle via Contraction Theory: Applications to Neural Networks, Control, and Learning}",
      journal = {arXiv e-prints},
          year = 2026,
             doi = {10.48550/arXiv.2604.15238},
archivePrefix = {arXiv},
       eprint = {2604.15238},
 primaryClass = {cs.SY},
        url = {https://scixplorer.org/abs/2026arXiv260415238G}
}

@article{simpson_diag_stab,
    author ="John W. Simpson-Porco and Nima Monshizadeh" ,
    title ="Diagonal Stability of Systems With Rank-1 Interconnections and Application to Automatic Generation Control in Power Systems",
    journal ="IEEE Trans. Control of Network Systems" ,
    year = "2022", volume="9", number="3", 
    pages="1518-1530",
}

@article{behind_hill_function,
    author = {Gonze, Didier AND Abou-Jaoudé, Wassim},
    journal = {PLOS ONE},
    title = {The {Goodwin} Model: Behind the {Hill} Function},
    year = {2013},
    volume = {8},    pages = {e69573},
      number = {8},
}

@book{vid_desoer,
author={C. A. Desoer and M. Vidyasagar},
title={Feedback Synthesis: Input-Output Properties},
publisher={SIAM}, address={Philadelphia},
year={2009}
}

@article{gonze2021,
    author ="D. Gonze and P. Ruoff" ,
    title = "The {Goodwin} Oscillator and its Legacy",
    journal = "Acta Biotheor.",
    year = "2021", volume="69",pages="857-874", number="4", 
}

@article{Woller_2014_3D_Goodwin,
year = {2014},
volume = {11},
number = {4},
pages = {045002},
author = {Aurore Woller and Didier Gonze and Thomas Erneux},
title = {The {Goodwin} model revisited: {Hopf} bifurcation, limit-cycle, and periodic entrainment},
journal = {Physical Biology},
}

@article{GOODWIN1965425,
title = {Oscillatory behavior in enzymatic control processes},
journal = {Advances in Enzyme Regulation},
volume = {3},
pages = {425-438},
year = {1965},
author = {B. C. Goodwin},
}

@article{ISOofPoly2011,
author = {Lemmens,  Bas and  Walsh,  Cormac},
title = {ISOMETRIES OF POLYHEDRAL {H}ILBERT GEOMETRIES},
journal = {J. Topology and Analysis},
volume = {03},
number = {02},
pages = {213-241},
year = {2011}
}

@article{ofiradditivestab,
      title={Orthant-Monotonic Norms and Additive {D}-Stability}, 
      author={Ron Ofir and Michael Margaliot},
      year={2026},
      url={https://arxiv.org/abs/2605.24567}, note=s, 
}

@book{bullo_contraction,
title={Contraction Theory for Dynamical Systems}, 
author={Francesco Bullo},
publisher={Kindle Direct Publishing},
year={2026},
url={http://motion.me.ucsb.edu/book-ctds},
edition={2},
}

@inproceedings{sontag_cotraction_tutorial,
title={Contraction Methods for Nonlinear Systems: A Brief Introduction and Some Open Problems},
author={Z. Aminzare and E. D. Sontag},
booktitle=CDC53,year={2014},
address={Los Angeles, CA},pages={3835-3847},
}

@article{orthant_mono_and_linear_programs,
title = {Orthant–Monotonic Norms and Overdetermined Linear Systems},
journal = {J. Approximation Theory},
volume = {88},
number = {2},
pages = {209-227},
year = {1997},
author = {K. Zietak},
}

@misc{chancelier2022orthantstrictlymonotonicnormsgeneralized,
      title={Orthant-Strictly Monotonic Norms, Generalized Top-$k$ and $k$-Support Norms and the $\ell_0$ Pseudonorm}, 
      author={Jean-Philippe Chancelier and Michel de Lara},
      year={2022},
      eprint={2001.10441},
      archivePrefix={arXiv},
      primaryClass={math.OC},
      url={https://arxiv.org/abs/2001.10441}, 
}

@book{book_log_norm,
    author = "Söderlind, G.",
    title = "Logarithmic Norms",address="Cham, Switzerland",
    publisher ="Springer",
    year = "2024",
}

@article{strom1975logarithmic,
  title={On logarithmic norms},
  author={Str{\"o}m, Torsten},
  journal={SIAM J.  Numerical Analysis},
  volume={12},
  number={5},
  pages={741-753},
  year={1975},
  publisher={SIAM}
}

@article{RFM_entrain,
author={M.  Margaliot and E. D. Sontag and T. Tuller},
title={Entrainment to Periodic Initiation and Transition Rates in a Computational Model for Gene Translation},
journal={PLoS ONE},
volume={9},
number={5},
pages={e96039},
year={2014}
}

@article{entrain2011,
author={G. Russo and  M. di Bernardo  and E. D. Sontag},
title={Global entrainment of transcriptional systems to periodic inputs},
journal=PLOSCB,
volume={6}, pages={e1000739}, year={2010},
}

@article{LOHMILLER1998683,
title = "On Contraction Analysis for Non-linear Systems",
journal = "Automatica",
volume = "34",
pages = "683-696",
year = "1998",
author = "W. Lohmiller and J.-J. E. Slotine",
}

@article{Bauer1961_mono_norms,
    author={F. L. Bauer and J. Stoer and C. Witzgall},
    title={Absolute and monotonic norms},
    journal={Numer. Math.},
    volume={3},
    pages={257-264},
    year={1961},
}

@article{kordercont,
title={$k$-contraction: theory and applications},
author={Chengshuai Wu and  Ilya Kanevskiy  and Michael Margaliot},
year={2022},
journal={Automatica},
volume={136},
pages={110048}
}

@article{LI_WANG_STAB,
title = {A Criterion for Stability of Matrices},
journal = {J. Mathematical Analysis and Applications},
volume = {225},
number = {1},
pages = {249-264},
year = {1998},
author = {Michael Y. Li and Liancheng Wang}
}

@article{GE2009736,
title = {A sufficient condition for additive \mbox{D-stability} and application to reaction–diffusion models},
journal = SCL,
volume = {58},
number = {10},
pages = {736-741},
year = {2009},
author = {Xiaoqing Ge and Murat Arcak},
}

@article{Chancelier2021CapraConvex,
  title = {Capra-Convexity,  Convex Factorization and Variational Formulations for the $\ell_0$ Pseudonorm},
  volume = {30},
  number = {2},
  journal = {Set-Valued and Variational Analysis},
  author = {Chancelier,  Jean-Philippe and De Lara,  Michel},
  year = {2021},
  pages = {597–619}
}

@article{Gershkov2020MonoNormsVoting,
    title = {Monotonic norms and orthogonal issues in multidimensional voting},
    journal = {Journal of Economic Theory},
    volume = {189},
    pages = {105103},
    year = {2020},
    issn = {0022-0531},
    author = {Alex Gershkov and Benny Moldovanu and Xianwen Shi},
}

@article{Manchester2015ControlCM,
  title={Control Contraction Metrics: Convex and Intrinsic Criteria for Nonlinear Feedback Design},
  author={Ian R. Manchester and Jean-Jacques E. Slotine},
  journal=TAC,
  year={2015},
  volume={62},number={6}, 
  pages={3046-3053},
}

@article{Unifying_Matrix_Stability_2019,
author = {Kushel, Olga Y.},
title = {Unifying Matrix Stability Concepts with a View to Applications},
journal = {SIAM Review},
volume = {61},
number = {4},
pages = {643-729},
year = {2019},
}

@article{Wang2001DiffusionDrivenInstability,
title = {Diffusion-Driven Instability in Reaction–Diffusion Systems},
journal = {Journal of Mathematical Analysis and Applications},
volume = {254},
number = {1},
pages = {138-153},
year = {2001},
author = {Liancheng Wang and Michael Y. Li},
}

@article{DePasquale2024seminorms,
  author={De Pasquale, Giulia and Smith, Kevin D. and Bullo, Francesco and Valcher, Maria Elena},
  journal=TAC, 
  title={Dual Seminorms, Ergodic Coefficients and Semicontraction Theory}, 
  year={2024},
  volume={69},
  number={5},
  pages={3040-3053},
}

@book{Seneta2006,
    title = {Non-negative Matrices and {Markov} Chains},
    author = {Eugene Seneta},
    year = {2006},
    Publisher = {Springer},
}

     \begin{IEEEbiography}
{Ron Ofir}  received his BSc   (cum laude) and   PhD in Elec.  Eng. from the Technion-Israel Institute of Technology in 2019  and 2024,  respectively. After that he was  a post-doc at the Dept. of Elec. Eng., Yale University, CT, USA.
His current research interests include compound matrices, contraction theory, consensus algorithms, 
and analysis and control of power systems.
 \end{IEEEbiography}

\begin{IEEEbiography}
    {Michael Margaliot}
 received the BSc (cum laude) and MSc degrees in
 Elec. Eng. from the Technion-Israel Institute of Technology-in
 1992 and 1995, respectively, and the PhD degree (summa cum laude) from Tel
 Aviv University in 1999. He was a post-doctoral fellow in the Dept. of
 Theoretical Math. at the Weizmann Institute of Science. In 2000, he
 joined the Dept. of Elec. Eng.-Systems, Tel Aviv University,
 where he is currently a Professor and holds the Chair of Systems and Control Theory. His  research
 interests include the stability analysis of differential inclusions and
 switched systems, optimal control theory, computation with
 words, Boolean control networks, contraction theory, $k$-positive systems, and systems biology.
 He is co-author of \emph{New Approaches to Fuzzy Modeling and Control: Design and
 Analysis}, World Scientific,~2000 and of \emph{Knowledge-Based Neurocomputing}, Springer,~2009. 
 He  served
as  an Associate Editor of~\emph{IEEE Transactions on Automatic Control} during 2015-2017.
\vspace*{-1.2cm}
\end{IEEEbiography}

\end{document}